\documentclass[twocolumn,showpacs,preprintnumbers,nofootinbib,aps,prd,superscriptaddress,10pt]{revtex4-1}
\usepackage{setspace}
\usepackage{bm,graphicx,epsfig,soul,latexsym,hyperref,mathrsfs,multirow,natbib,url}
\usepackage[usenames]{xcolor}
\usepackage{amsmath}
\usepackage{amssymb}
\usepackage{float}
\usepackage[english]{babel}
\usepackage[normalem]{ulem}
\usepackage[detect-all]{siunitx}
\usepackage{mathtools,leftindex,tensor,mhchem}
\usepackage{rotating} %for rotating the table in landscape mode
\usepackage{comment}
\usepackage{xurl}

\definecolor{darkgreen}{rgb}{0,0.5,0}
\hypersetup{
    unicode=false,          % non-Latin characters in Acrobat’s bookmarks
    pdftoolbar=true,        % show Acrobat’s toolbar?
    pdfmenubar=true,        % show Acrobat’s menu?
    pdffitwindow=false,     % window fit to page when opened
    pdfstartview={FitH},    % fits the width of the page to the window
    pdftitle={Quasi-Keplerian parametrization of eccentric equatorial Kerr geodesics in harmonic coordinates through fifth post-Newtonian order},    % title
    pdfauthor={M. Laxman},     % author
    pdfsubject={Post-Newtonian dynamics of eccentric equatorial Kerr geodesics in harmonic coordinates},   % subject of the document
    pdfcreator={Creator},   % creator of the document
    pdfproducer={Producer}, % producer of the document
    pdfkeywords={quasi-Keplerian parametrization, Kerr geodesics, harmonic coordinates, post-Newtonian theory, black hole perturbation theory, eccentric orbits},
    pdfnewwindow=true,      % links in new window
    colorlinks=true,       % false: boxed links; true: colored links
    hypertexnames=false,
    linkcolor=red,          % color of internal links
    citecolor=blue,        % color of links to bibliography
    filecolor=magenta,      % color of file links
    urlcolor=blue,
    linktocpage=true
}

\allowdisplaybreaks
\begin{document}
\title{Quasi-Keplerian parametrization of eccentric equatorial Kerr geodesics in harmonic coordinates through fifth post-Newtonian order}
%%%%%%%%%%%%%%%%%%%%%%%%%%%%%%%%%%%%
\author{M. Laxman}
\email{mlaxman@physics.iitm.ac.in}
\affiliation{Department of Physics, Indian Institute of Technology Madras, Chennai 600036, India}
\affiliation{Centre for Strings, Gravitation and Cosmology, Department of Physics, Indian Institute of Technology Madras, Chennai 600036, India}
%%%%%%%%%%%%%%%%%%%%%%%%%%%%%%%%%%%%
\begin{abstract}
We derive the quasi-Keplerian (QK) parametrization of eccentric equatorial geodesics of a nonspinning secondary around a Kerr black hole in harmonic coordinates, extending the known Schwarzschild result to include the spin of the primary. We obtain the relations between the Darwin parametrization in Boyer--Lindquist coordinates, commonly used in black hole perturbation theory, and the QK orbital elements and parametrizing functions through fifth post-Newtonian (5PN) order, exact in the eccentricity and including all spin contributions that enter at this order. Both the Kepler equation and the azimuthal equation retain the QK form. We also express all QK quantities in terms of the energy and angular momentum variables $\varepsilon$ and $j$ commonly used in PN theory. In the Schwarzschild limit, our results reduce to the known 5PN QK results, and in the test-mass limit of PN theory they agree with the 3PN results for aligned-spin binaries.
\end{abstract}
%%%%%%%%%%%%%%%%%%%%%%%%%%%%%%%%%%%%
\date{\today}
\maketitle
\section{Introduction}
\label{sec:intro}
\noindent
Gravitational-wave (GW) signals from compact binaries with a large mass ratio, such as intermediate- and extreme-mass-ratio inspirals (IMRIs and EMRIs), are primary targets for future space-based detectors: EMRIs and heavier IMRIs for milli-Hertz missions such as LISA~\cite{LISA:2017pwj, Colpi:2024xhw, Babak:2017tow}, TianQin~\cite{TianQin:2015yph}, and Taiji~\cite{Hu:2017mde}, and lighter IMRIs for proposed deci-Hertz missions~\cite{Mandel:2008bc, Amaro-Seoane:2018gbb, Kawamura:2020pcg, Giri:2026imri}. Many of these systems are expected to form through dynamical interactions in dense stellar environments and can therefore retain significant eccentricity in the detector band~\cite{Amaro-Seoane:2007osp, Hong:2015aba, Haster:2016ewz, Leigh:2014oda, Antonini:2019ulv, Gondan:2020svr}, while the central black holes (BHs) are expected to be spinning~\cite{Reynolds:2020jwt}. Because these systems complete a large number of orbits in band, templates that neglect eccentricity lose signal and bias the inferred parameters~\cite{Ramos-Buades:2020eju, Favata:2021vhw, Bhat:2022amc, Divyajyoti:2023rht, Giri:2026imri}. Waveform models for such systems increasingly combine post-Newtonian (PN) and black hole perturbation (BHP) or self-force results, both within the effective-one-body framework~\cite{Nagar:2022fep, Albanesi:2023bgi, vandeMeent:2023ols, Leather:2025nhu} and in hybrid models~\cite{Honet:2025gge, Laxman:2026xts}. PN, self-force, and BHP results have also been combined in inspiral-merger-ringdown models for moderately asymmetric binaries~\cite{Huerta:2017kez, Paul:2024ujx, Manna:2026hzd}.

PN theory applies to binaries of arbitrary mass ratio, but extending it to high orders is increasingly difficult~\cite{Blanchet:2023sbv}. BHP theory is restricted to the small-mass-ratio limit, but it can be carried to very high PN orders~\cite{Fujita:2012cm}; see Refs.~\cite{Sasaki:2003xr, Pound:2021qin} for reviews. For circular orbits, combining the two is comparatively direct, since both describe the motion in terms of the orbital frequency. For eccentric orbits it is not, because the two approaches parametrize the motion differently, and even the definition of the orbital eccentricity differs between them. A direct comparison, or a hybrid model, therefore requires an explicit dictionary between the orbital elements used in the two approaches~\cite{Arun:2007sg, Arun:2009mc, Munna:2020iju}.

In BHP theory, bound geodesics are conveniently described by the Darwin parametrization in Boyer--Lindquist (BL) coordinates~\cite{1961RSPSA.263...39D, PhysRevD.50.3816, PhysRevD.81.084021}. For eccentric orbits, BHP results have been pushed to high PN orders: the energy and angular momentum fluxes are known through 19PN for Schwarzschild~\cite{Munna:2020iju} and through 6PN for generic Kerr orbits~\cite{Sago:2026gxb}, extending earlier 4PN results~\cite{Sago:2015rpa}, in both cases as series in the eccentricity, while for eccentric equatorial Kerr orbits the fluxes have recently been obtained through 10PN~\cite{castillo2026postnewtonianexpansionenergyangular}; analytic adiabatic waveforms have also been constructed~\cite{Isoyama:2021jjd}. These results are expressed in terms of BHP orbital parameters, such as the Darwin parameters $(p,e)$, rather than the orbital elements of PN theory.

In PN theory, the conservative dynamics of eccentric binaries is described by the quasi-Keplerian (QK) parametrization in harmonic (H) coordinates~\cite{Blanchet:2013haa, damour-1985, Damour:1988mr, 1993PhLA..174..196S, 1995CQGra..12..983W}, which is known through 3PN order for nonspinning binaries~\cite{Memmesheimer:2004cv, Moore:2016qxz}. Spin effects were included at lower orders~\cite{Konigsdorffer:2005sc, Klein:2010ti, Tessmer:2010hp, Tessmer:2012xr} and, more recently, through 3PN order for aligned spins~\cite{Henry:2023tka}; for aligned spins, the relations between the constants of motion and the fundamental frequencies of eccentric orbits have also been extended to 4PN order~\cite{Trestini:2026fvg}. 
For a Schwarzschild BH, the complete dictionary between the Darwin and QK parametrizations was constructed through 5PN order in Ref.~\cite{Munna:2020iju}. For a spinning (Kerr) BH, however, the corresponding dictionary has, to our knowledge, not been constructed to comparable PN order; the existing aligned-spin PN results provide it only at lower orders in the test-mass limit.

In this paper, we construct this dictionary. We consider a nonspinning test mass on an eccentric, equatorial orbit around a Kerr BH, and obtain the QK parametrization of its geodesic motion in harmonic coordinates through 5PN order, exact in the eccentricity and including all spin contributions that enter at this order. We work in the harmonic coordinates of Ruiz~\cite{Ruiz:1986}, in which the time and azimuthal coordinates coincide with their BL counterparts 
and, on the equatorial plane, only the radial coordinate is transformed; these coordinates have recently also been obtained to all orders in the spin from a perturbative construction~\cite{Sadu:2026wnn,Xing:2026rad}. Our strategy, which extends that of Ref.~\cite{Munna:2020iju} for the Schwarzschild case, is as follows. Evaluating the relation between the BL and harmonic radial coordinates at the turning points of the Darwin solution gives the QK semi-major axis $a_r$ and radial eccentricity $e_r$. The same radial relation determines the dependence of the relativistic anomaly $\chi$ of the Darwin parametrization on the eccentric anomaly $u$ of the QK parametrization, which keeps its Keplerian form in the Schwarzschild case~\cite{Munna:2020iju} but acquires spin-dependent corrections for Kerr. Using it, we expand the equations for the time and azimuthal motion through 5PN order and compare the results with the general QK structure to read off the time and azimuthal eccentricities, $e_t$ and $e_\varphi$, and the functions that parametrize the motion. Finally, we express all QK quantities in terms of the energy and angular momentum variables $\varepsilon$ and $j$, which in the test-mass limit coincide with the variables used in PN theory. The main results of this work are the following.

\begin{itemize}
\item The QK orbital elements $a_r$, $e_r$, $e_t$, and $e_\varphi$ through 5PN order, exact in the eccentricity and including all spin contributions that enter at this order, together with, for completeness, the radial frequency $\Omega_r$ and the periastron advance parameter $K$.
\item The Kepler and azimuthal equations in the QK form, together with all the functions that parametrize them, through the same order. All results are given in terms of both the Darwin and PN parameters.
\item In the Schwarzschild limit $(a=0)$, our results agree with those of Ref.~\cite{Munna:2020iju} through 5PN order. In the test-mass limit, the aligned-spin PN results agree with ours: those of Ref.~\cite{Henry:2023tka} through 3PN order for the spin-dependent terms, and those of Ref.~\cite{Trestini:2026fvg} for $\Omega_r$ and $K$ through 4PN order.
\end{itemize}
The paper is organized as follows. In Sec.~\ref{sec:Kerr_geodesics}, we review equatorial Kerr geodesics in the Darwin parametrization, the QK parametrization in harmonic coordinates, and the relation between BL and harmonic coordinates. Section~\ref{sec:QK_radial} treats the radial motion and gives $a_r$, $e_r$, and $e_t$ in terms of the Darwin parameters. Section~\ref{sec:azimuthal_in_QK} treats the azimuthal motion and gives $e_{\varphi}$ and the parametrizing functions of the azimuthal and Kepler equations, again in terms of the Darwin parameters. In Sec.~\ref{sec:final_results}, we express the QK orbital elements, $\Omega_r$, and $K$ in terms of the PN parameters $\varepsilon$ and $j$, and compare them with results in the literature. Section~\ref{sec:concl} summarizes our findings. The parametrizing functions of the Kepler and azimuthal equations in terms of $\varepsilon$ and $j$, and their comparison with results in the literature, are given in Appendix~\ref{App:A}. The orbital elements and parametrizing functions, in terms of both $(p,e)$ and $(\varepsilon,j)$, together with the intermediate relations giving the relativistic anomaly $\chi(u)$ and the harmonic time $t_{\rm H}(u)$ in terms of the eccentric anomaly, are provided in the Supplemental Material~\cite{Laxman:2026QKsuppl}. We use geometric units, $G=c=1$, and, from Sec.~\ref{sec:QK_radial} on, set $M=1$.
%%%%%%%%%%%%%%%%%%%%%%%%%%%%%%%%%%%%%%%%%%%%%%%%%%%%%%%%%%%%%%%%
%%%%%%%%%%%%%%%%%%%%%%%%%%%%%%%%%%%%%%%%%%%%%%%%%%%%%%%%%%%%%%%%
\section{Equatorial Kerr geodesics in the Darwin and quasi-Keplerian parametrizations}
\label{sec:Kerr_geodesics}
In this section we review bound, eccentric geodesics on equatorial orbits in the Kerr spacetime, together with the differential equations and solutions that describe them in two parametrizations: the Darwin parametrization~\cite{1961RSPSA.263...39D, PhysRevD.50.3816, PhysRevD.81.084021} in BL coordinates, and the quasi-Keplerian parametrization~\cite{Blanchet:2013haa} in harmonic coordinates. In Sec.~\ref{subsec:BL_and_harmonic_relation}, we then establish the relation between the two coordinate systems as a series expansion in the radial coordinate. 
%%%%%%%%%%%%%%%%%%%%%%%%%%%
%%%%%%%%%%%%%%%%%%%%%%%%%%
\subsection{Darwin parametrization in Boyer--Lindquist coordinates}
\label{subsec:darwin_In_BL}
Geodesic motion in Kerr spacetime is integrable~\cite{Carter:1968rr}, and bound equatorial orbits, together with their turning points and fundamental frequencies, have been studied extensively~\cite{Bardeen:1972fi, Chandrasekhar1983, Glampedakis:2002ya, Schmidt:2002qk, Drasco:2003ky, Fujita:2009bp, Bini:2016qtx, vandeMeent:2019cam}. 
The orbit is characterized by the conserved specific energy $\mathcal{E} = 1-\varepsilon/2$ and specific angular momentum $\mathcal{L}=\sqrt{jM^2/\varepsilon}$, where $\varepsilon$ and $j$ are the energy and angular momentum variables commonly used in PN theory, which in the test-mass limit equal $\varepsilon=-2E$ and $j=-2Eh^2$, with $E$ the reduced binding energy and $h$ the reduced orbital angular momentum~\cite{Blanchet:2013haa, Arun:2007sg, Henry:2023tka, Trestini:2026fvg}.\footnote{For equatorial Kerr geodesics, the spin enters only through the functional forms of $\mathcal{E}(p,e,\tilde a)$ and $\mathcal{L}(p,e,\tilde a)$, while the relations between $(\mathcal{E},\mathcal{L})$ and $(\varepsilon,j)$~\cite{Barausse:2009aa, Favata:2010ic} are the same as in the Schwarzschild case~\cite{Munna:2020iju}. We take $\mathcal{L}>0$, so that $\tilde a>0$ ($\tilde a<0$) corresponds to prograde (retrograde) orbits, as for aligned (anti-aligned) spins in PN theory~\cite{Henry:2023tka}.} We describe bound equatorial geodesics of a Kerr BH of mass $M$ and dimensionless spin parameter $\tilde{a}=a/M$ using the Darwin parametrization in BL coordinates, following the notation of Ref.~\cite{Munna:2023wce}; this parametrization has also been used to obtain high-order PN expansions in BHP theory~\cite{Munna:2020iju, Munna:2023vds, castillo2026postnewtonianexpansionenergyangular, Munna:2023wce,Bini:2019lcd}. In this parametrization, the radial coordinate takes the form
\begin{align}
\label{eq:kepler_radialSoln}
    r(\chi) &= \frac{pM}{1+e\cos \chi}\,,
\end{align}
where the geometric quantities $p$ and $e$ are the dimensionless semi-latus rectum and the eccentricity, respectively, and the angle $\chi$ is the relativistic anomaly~\cite{1961RSPSA.263...39D, Bini:2019lcd, castillo2026postnewtonianexpansionenergyangular}. Equivalently, $p$ and $e$ are defined in terms of the radial turning points of the orbit as
\begin{align}
\label{eq:p_e_inBL}
    p = \frac{2\,r_{+}r_{-}}{M(r_{+}+r_{-})}\,, \nonumber\\
    e = \frac{r_{+}-r_{-}}{r_{+}+r_{-}}\,,
\end{align}
where $r_{+}$ and $r_{-}$ are the BL radii at apastron and periastron, reached at $\chi=\pi$ and $\chi=0$, respectively. Solving these relations gives $r_+$ and $r_-$ in terms of $p$ and $e$, in agreement with Eq.~\eqref{eq:kepler_radialSoln} at these values of $\chi$:
\begin{align}
\label{eq:BL_In_pe}
    r_{+} = \frac{pM}{1-e}\,, \qquad r_{-} = \frac{pM}{1+e}\,.
\end{align}
The specific energy $\mathcal{E}$ and the redefined specific angular momentum $\hat{\mathcal{L}} = \mathcal{L}/M - \tilde{a} \mathcal{E}$ are related to $p$ and $e$ by~\cite{Munna:2023wce}
\begin{align}
\label{eq:En2Inep}
    \mathcal{E}^2 = \frac{(1-e^2)^2 \hat{\mathcal{L}}^2}{p^3}+1-\frac{1-e^2}{p}\,,
\end{align}
\begin{align}
\label{eq:EnInep}
    \mathcal{E} = -\frac{p-3-e^2}{2 \tilde{a} p}\hat{\mathcal{L}}-\frac{\tilde{a}^2-p}{2 \tilde{a} \hat{\mathcal{L}}}\,.
\end{align}
These relations can be solved exactly for $\mathcal{E}(p,e,\tilde{a})$ and $\hat{\mathcal{L}}(p,e,\tilde{a})$. In terms of these quantities, the differential equations for $(t,\varphi)$ become~\cite{Munna:2023wce,Bini:2019lcd}
\begin{widetext}    
\begin{align}
\label{eq:dtaubydchi_and_dtbydchi}
    \frac{d\tau}{d\chi} &= \frac{M p^{3/2}}{(1+e \cos (\chi ))^2 \sqrt{1+\mathcal{\hat{L}}^2 \left(e^2-2 e \cos (\chi )-3\right)/p^2}} \,,\nonumber \\
    \frac{dt}{d\chi} &= \frac{d\tau}{d\chi}\bigg(\frac{\mathcal{E}+\tilde{a}^2 \mathcal{E} (1+e \cos (\chi ))^2/p^2-2 \tilde{a} \mathcal{\hat{L}} (1+e \cos (\chi ))^3/p^3}{1-2 (1+e \cos (\chi ))/p+\tilde{a}^2 (1+e \cos (\chi ))^2/p^2}\bigg)\,,
\end{align}
\begin{align}
\label{eq:dphibydchi}
    \frac{d\varphi}{d\chi} &= \frac{\mathcal{L}/M-2 \mathcal{\hat{L}}(1+e \cos (\chi ))/p}{\sqrt{p}\,\big(1-2 (1+e \cos (\chi ))/p+\tilde{a}^2 (1+e \cos (\chi ))^2/p^2\big)\sqrt{1+\mathcal{\hat{L}}^2(e^2-2e\cos(\chi) -3)/p^2}}\,,
\end{align}
\end{widetext}
where $\tau$ is the proper time. Since $\mathcal{E}$ and $\hat{\mathcal{L}}$ are known exactly, they can be expanded in powers of $1/p$ to any desired PN order, with coefficients exact in $e$ and containing all powers of $\tilde{a}$ that appear at each order.\footnote{Because $1/p\sim M/r$ on the orbit [Eq.~\eqref{eq:kepler_radialSoln}], a series in $1/p$ that extends to relative order $1/p^n$ beyond its leading term is said to be $n$PN accurate.} Substituting these expansions into Eq.~\eqref{eq:dtaubydchi_and_dtbydchi} and integrating yields $t(\chi)$ to the same order. Carrying out this procedure through 5PN order, the radial frequency is obtained as
\begin{align}
\label{eq:radialfreqn_BHP}
    \Omega_r &= \frac{2\pi}{T_r} = \frac{2\pi}{t(2\pi)-t(0)}\,,
\end{align}
where $T_r$ is the radial period, i.e., the coordinate time between two successive periastron passages. Similarly, Eq.~\eqref{eq:dphibydchi} can be expanded through 5PN order and integrated to obtain $\varphi(\chi)$, and hence the mean azimuthal frequency $\Omega_{\varphi}$:
\begin{align}
\label{eq:AzimuthalFreq_BHP}
    \Omega_{\varphi} &= \frac{\varphi(2\pi)-\varphi(0)}{T_r}\,.
\end{align}
The radial and azimuthal frequencies, expanded in $1/p$ with coefficients exact in $e$ and $\tilde{a}$, also give the periastron advance parameter $K=\Omega_{\varphi}/\Omega_r$ of the eccentric orbit.\footnote{Expressions for $\Omega_r$ ($M=1$) and $K$ through 5PN order are provided in the Supplemental Material~\cite{Laxman:2026QKsuppl}.}
%%%%%%%%%%%%%%%%%%%%%%%%%%%
%%%%%%%%%%%%%%%%%%%%%%%%%%
\subsection{Quasi-Keplerian parametrization in harmonic coordinates}
\label{subsec:QK_in_harmonic}
In the QK parametrization~\cite{damour-1985, Damour:1988mr, 1993PhLA..174..196S, 1995CQGra..12..983W, Memmesheimer:2004cv, Boetzel:2017zza, Konigsdorffer:2005sc, Klein:2010ti, Tessmer:2010hp,Tessmer:2012xr, Henry:2023tka}, the motion of eccentric binaries with aligned spins takes the following general form in harmonic coordinates~\cite{Sridhar:2024zms, Henry:2023tka}:
\begin{align}
\label{eq:PN_qk_eqns}
    r_{\mathrm{H}} &= a_r(1-e_r \cos u)\,, \nonumber\\
    \omega_rt_{\rm H} &= u-e_t \sin u + f_t \sin V + g_t (V-u) \nonumber \\
    & + i_t \sin 2V + h_t \sin 3V + \cdots\,, \nonumber \\
    V(u) &= 2 \arctan \bigg( \sqrt{\frac{1+e_{\varphi}}{1-e_{\varphi}}} \tan \frac{u}{2}  \bigg)\,, \nonumber \\
    \varphi_{\rm H}/(1+k) &= V + f_{\varphi}\sin 2V + g_{\varphi}\sin 3V + i_{\varphi}\sin 4V + \cdots \,.
\end{align} 
Here $t_{\rm H}$, $r_{\rm H}$, and $\varphi_{\rm H}$ are the time, radial, and azimuthal harmonic (H) coordinates, respectively; for the orbital elements and parametrizing functions we follow the definitions of Refs.~\cite{Memmesheimer:2004cv,Sridhar:2024zms,Henry:2023tka} and the labeling of Refs.~\cite{Memmesheimer:2004cv,Sridhar:2024zms}. The radial motion is described by the semi-major axis $a_r$ and the radial eccentricity $e_r$, defined through the radial turning points as
\begin{align}
\label{eq:ar_er_InPN}
     a_r &= \frac{r_{\rm H+}+r_{\rm H-}}{2} \,, \nonumber\\
     e_r &= \frac{r_{\rm H+}-r_{\rm H-}}{r_{\rm H+}+r_{\rm H-}} \,,
\end{align}
where $r_{\rm H+}$ and $r_{\rm H-}$ are the harmonic radii at apastron and periastron, respectively, reached at $u=\pi$ and $u=0$. The motion is described in terms of three anomalies. The eccentric anomaly $u$ parametrizes the radial motion, $r_{\rm H}(u)$. The mean anomaly $\omega_r t_{\rm H}$, the left-hand side of the generalized Kepler equation, relates $u$ to the time, where $\omega_r=2\pi/P$ is the radial frequency and $P$ the radial (periastron to periastron) period. The true anomaly $V$ parametrizes the azimuthal motion, $\varphi_{\rm H}/(1+k)$, where $1+k=\Phi/(2\pi)$, with $\Phi$ the angle swept by $\varphi_{\rm H}$ during one radial period. The periastron advance parameter $1+k$ defines the mean azimuthal frequency $\omega_\varphi=(1+k)\,\omega_r$. Since $V$ is related to $u$ by the Keplerian relation $V(u)$, the eccentric anomaly serves as a single parameter in terms of which the radial, time, and azimuthal motion are all expressed. The functions $(f_t, i_t, h_t)$ multiply the trigonometric terms of the Kepler equation, while $g_t$ is the coefficient of the $(V-u)$ term; similarly, $(f_{\varphi}, g_{\varphi}, i_{\varphi},\dots)$ are the coefficients of the trigonometric terms of the azimuthal motion. The time eccentricity $e_t$ is the coefficient of the only $\sin u$ term in the Kepler equation, whereas the azimuthal eccentricity $e_{\varphi}$ is defined such that no $\sin V$ term appears in the azimuthal motion. PN theory thus distinguishes three eccentricities, $(e_r, e_t, e_{\varphi})$, which coincide at Newtonian order and differ through PN corrections~\cite{damour-1985, Memmesheimer:2004cv, Henry:2023tka}. Through 3PN order the Kepler equation contains the terms shown in Eq.~\eqref{eq:PN_qk_eqns}; further harmonics may appear at higher orders, but for the present case none are needed through 5PN order (Secs.~\ref{sec:QK_radial} and~\ref{sec:azimuthal_in_QK}).
%%%%%%%%%%%%%%%%%%%%%%%%%%%
%%%%%%%%%%%%%%%%%%%%%%%%%%
\subsection{Relation between Boyer--Lindquist and harmonic coordinates}
\label{subsec:BL_and_harmonic_relation}
Harmonic coordinates $(t_{\rm H},X,Y,Z)$ are coordinates each of which, regarded as a scalar function on spacetime, satisfies the covariant wave equation of the background metric~\cite{Weinberg:1972kfs, Fock:1959}; here $t_{\rm H}$ is the harmonic time and $(X,Y,Z)$ are the spatial, asymptotically Cartesian, harmonic coordinates. These coordinates are not unique, since the wave equation admits solutions that decay at infinity, so that different harmonic coordinate systems can share the same asymptotically Cartesian behavior~\cite{Bicak:2005ab, Liu:1998}.

For the Kerr spacetime, several harmonic coordinate systems have been constructed starting from BL coordinates $(t,r,\theta,\varphi)$. Ruiz~\cite{Ruiz:1986} obtained harmonic coordinates in which both the time and the azimuthal coordinate coincide with their BL counterparts, and Liu~\cite{Liu:1998} constructed the most general harmonic coordinates of this form, which include those of Ruiz as a special case; more recently, the coordinates of Ruiz have also been obtained to all orders in the spin from a perturbative construction~\cite{Sadu:2026wnn, Xing:2026rad}. In the coordinates of Cook and Scheel~\cite{Cook:1997qc}, for which Jiang and Lin~\cite{2014GReGr..46.1671J} derived the harmonic metric explicitly, the harmonic time also coincides with the BL time, but the harmonic azimuth is shifted with respect to the BL one by a function of $r$. Explicitly, the coordinates of Ruiz are
\begin{equation}
\label{eq:Ruiz_coordinates}
t_{\rm H}=t,\quad X+iY=H(r)\,\sin\theta\,e^{i\varphi},\quad Z=(r-M)\cos\theta,
\end{equation}
where $i$ is the imaginary unit and the radial function $H(r)$ is given by~\cite{Ruiz:1986}
\begin{subequations}
    \begin{align}
\label{eq:Ruiz_H}
H(r)&=(r-M)\cos\eta(r)+a\sin\eta(r),\\
\eta(r)& =\frac{a}{\mathcal{R}_{+}-\mathcal{R}_{-}}\ln\frac{r-\mathcal{R}_{-}}{r-\mathcal{R}_{+}},
\end{align}
\end{subequations}
with $\mathcal{R}_{\pm}=M\pm\sqrt{M^2-a^2}$. For equatorial orbits ($\theta=\pi/2$, hence $Z=0$), the coordinates of Eq.~\eqref{eq:Ruiz_coordinates} are related to the BL coordinates by
\begin{align}
\label{eq:coordinate_conv}
t_{\rm H}=t\,,\qquad r_{\rm H}=\sqrt{X^2 + Y^2} = H(r)\,,\qquad \varphi_{\rm H}=\varphi\,.
\end{align}
In the Schwarzschild limit ($a=0$), $\eta(r)=0$ and $H(r)=r-M$, and Eq.~\eqref{eq:coordinate_conv} reduces to the relation between BL and harmonic coordinates used in Ref.~\cite{Munna:2020iju}. As in the Schwarzschild case~\cite{Weinberg:1972kfs, Munna:2020iju}, in these coordinates the time and azimuthal coordinates coincide with their BL counterparts, and only the radial coordinate is modified: in addition to the shift $r\to r-M$ of the Schwarzschild case, it now acquires spin-dependent corrections. This choice has two advantages. First, the Darwin solution for the azimuthal motion in BL coordinates carries over to harmonic coordinates without any transformation, so that only the radial relation has to be converted. Second, it is the direct extension of the Schwarzschild construction of Ref.~\cite{Munna:2020iju}, to which our results reduce for $a=0$. We therefore adopt the coordinates of Eq.~\eqref{eq:Ruiz_coordinates} throughout this work, and show in Secs.~\ref{sec:QK_radial} and~\ref{sec:azimuthal_in_QK} that, in these coordinates, the radial, time, and azimuthal motion take the QK form of Eq.~\eqref{eq:PN_qk_eqns}.

For the PN expansion we need $r_{\rm H}$ as a series in $M/r$. This radial relation enters all QK quantities, through $a_r$, $e_r$, and the relation between the relativistic and eccentric anomalies. Since $M/r\sim1/p$ on the orbit [Eq.~\eqref{eq:kepler_radialSoln}], each power of $M/r$ beyond the leading term, $r_{\rm H}\simeq r$, corresponds to one PN order, so that through 5PN order $r_{\rm H}$ is needed through relative order $(M/r)^5$, i.e., through the $\mathcal{O}(1/r^4)$ terms. Expanding Eq.~\eqref{eq:Ruiz_H} in the weak-field regime, $M/r\ll1$ (which also implies $|a|/r\ll1$, since $|a|\le M$), first in $a/R$, with $R=r-M$, and then in $M/r$ (cf.\ Refs.~\cite{Hergt:2007ha, PhysRevD.93.104057}), gives
\begin{widetext}
\begin{align}
\label{eq:Radial_coord_conv_expanded}
r_{\rm H}=(r-M)+\frac{a^2}{2}\bigg[\frac{1}{r}+\frac{M}{r^2}+\frac{M^2}{r^3}+\frac{M^3}{r^4}\bigg]-\frac{a^4}{8}\bigg[\frac{1}{r^3}+\frac{3M}{r^4}\bigg]+\mathcal{O}\bigg(\frac{1}{r^5}\bigg)\,.
\end{align}
\end{widetext}
Equation~\eqref{eq:Radial_coord_conv_expanded} contains all spin contributions through $\mathcal{O}(1/r^4)$; terms of order $a^6$ first appear at $\mathcal{O}(1/r^5)$ and do not contribute through 5PN order. From here on we set $M=1$, so that $a$ denotes the dimensionless spin parameter $\tilde{a}=a/M$ (often denoted $q$ in BHP theory~\cite{Sasaki:2003xr} and corresponding to the dimensionless spin of the primary in PN theory~\cite{Henry:2023tka}); factors of $M$ can be restored by dimensional analysis.
%%%%%%%%%%%%%%%%%%%%%%%%%%%%%%%%%%%%%%%%%%%%%%%%%%%%%%%%%%%%%%%%
%%%%%%%%%%%%%%%%%%%%%%%%%%%%%%%%%%%%%%%%%%%%%%%%%%%%%%%%%%%%%%%%
\section{Radial motion and the quasi-Keplerian parametrization}
\label{sec:QK_radial}
In this section we derive the radial elements $a_r$ and $e_r$ and the time eccentricity $e_t$ in terms of the Darwin parameters $(p,e)$. The semi-major axis $a_r$ and the radial eccentricity $e_r$ follow directly from the radial coordinate relation: evaluating the expansion of $r_{\rm H}$, Eq.~\eqref{eq:Radial_coord_conv_expanded}, at the BL turning points, Eq.~\eqref{eq:BL_In_pe}, and inserting the resulting harmonic radii $r_{\rm H\pm}$ into the definitions of $a_r$ and $e_r$, Eq.~\eqref{eq:ar_er_InPN}, we obtain through 5PN order
\begin{widetext}
\begin{align}
\label{eq:ar_InBL}
     a_r &= \frac{p}{1-e^2} - 1 + \frac{a^2}{2}\bigg[\frac{1}{p}+\frac{1+e^2}{p^2}+\frac{1+3e^2}{p^3}+\frac{1+6e^2+e^4}{p^4} \bigg] - \frac{a^4}{8}\bigg[\frac{1+3e^2}{p^3} +\frac{3(1+6e^2+e^4)}{p^4} \bigg] +\mathcal{O}\bigg(\frac{1}{p^5}\bigg)\,,
\end{align}
\begin{align}
\label{eq:er_InBL}
     e_r &= \frac{e\,p}{p-1+e^2} -a^2e(1-e^2)\bigg[\frac{1}{p^2} + \frac{3-e^2}{p^3} + \frac{6-3e^2+e^4}{p^4} + \frac{10-5 e^2+4 e^4-e^6}{p^5} \bigg] +a^4e(1-e^2) \bigg[\frac{1}{p^4} + \frac{5+e^2}{p^5}  \bigg] \nonumber \\
     & + \mathcal{O}\bigg(\frac{1}{p^6}\bigg)\,.
\end{align}
\end{widetext}
In the Schwarzschild limit $(a=0)$, these results reproduce the expressions for $a_r$ and $e_r$ of Ref.~\cite{Munna:2020iju}. Since for $a=0$ the radial relation reduces to $r_{\rm H}=r-M$, the spin-independent terms are exact, and only the spin-dependent terms are expanded through 5PN order. The expansions are valid to arbitrary order in the eccentricity and include all spin effects that contribute through 5PN order.

The time eccentricity $e_t$, in contrast, is not determined by the radial turning points. It is defined through the Kepler equation as the coefficient of the $\sin u$ term when the mean anomaly $\omega_r t_{\rm H}$ is written as a function of the eccentric anomaly $u$ (Sec.~\ref{subsec:QK_in_harmonic}). Two ingredients of the Kepler equation carry over directly from the Darwin description. First, since the time coordinate is the same in the BL and harmonic systems, $t_{\rm H}=t$ [Eq.~\eqref{eq:coordinate_conv}], the Darwin expression for $dt/d\chi$, Eq.~\eqref{eq:dtaubydchi_and_dtbydchi}, also gives $dt_{\rm H}/d\chi$. Second, since $t_{\rm H}=t$ and the periastron passages are the same in the Darwin and QK descriptions ($\chi=0$ and $2\pi$ correspond to $u=0$ and $2\pi$, since $a_r$ and $e_r$ are defined through the turning points), the QK radial period $P$ equals the Darwin one, $T_r$, so that the QK radial frequency $\omega_r=2\pi/P$ coincides with the Darwin one, $\Omega_r=2\pi/T_r$ of Eq.~\eqref{eq:radialfreqn_BHP}, and the mean anomaly $\omega_r t_{\rm H}$ with $\Omega_r t_{\rm H}$. What does not carry over is the anomaly: the Darwin expression for $dt/d\chi$ is written in terms of the relativistic anomaly $\chi$, whereas $e_t$ can only be read off once the time is written in terms of $u$. We therefore first derive the relation $\chi(u)$ between the two anomalies, and then use it to write the time, and hence the Kepler equation, in terms of $u$.

This relation follows from the radial motion. Since the eccentric anomaly $u$ is defined by the QK radial equation, $r_{\rm H}=a_r(1-e_r\cos u)$, the relation $\chi(u)$ is fixed by requiring that the Darwin radial solution, Eq.~\eqref{eq:kepler_radialSoln}, expressed in harmonic coordinates through Eq.~\eqref{eq:Radial_coord_conv_expanded}, take this form, with $a_r$ and $e_r$ given by Eqs.~\eqref{eq:ar_InBL} and~\eqref{eq:er_InBL}. Following Ref.~\cite{Munna:2020iju}, we first introduce an auxiliary variable $\tilde{u}$, standing in for the eccentric anomaly, through the Keplerian-form relation
\begin{equation}
\label{eq:chi_In_utilde}
\chi=2\arctan\bigg[\sqrt{\frac{1+e}{1-e}}\tan\frac{\tilde{u}}{2}\bigg],
\end{equation}
for which $1+e\cos\chi=(1-e^2)/(1-e\cos\tilde{u})$, so that the Darwin radial solution, Eq.~\eqref{eq:kepler_radialSoln}, becomes
\begin{equation}
\label{eq:r_In_utilde}
r=\frac{p\,(1-e\cos\tilde{u})}{1-e^2}\,.
\end{equation}
Inserting Eq.~\eqref{eq:r_In_utilde} into the radial relation, Eq.~\eqref{eq:Radial_coord_conv_expanded}, and writing the spin-independent part explicitly, gives the harmonic radius as
\begin{align}
\label{eq:rH_In_utilde}
    r_{\rm H} &= \bigg[\frac{p}{1-e^2}(1-e\cos\tilde{u})-1\bigg]+\frac{a^2}{2}\bigg[\frac{1}{r}+\frac{1}{r^2}+\frac{1}{r^3}  +\frac{1}{r^4}\bigg] \nonumber \\
    & - \frac{a^4}{8}\bigg[\frac{1}{r^3}+\frac{3}{r^4}\bigg]+\mathcal{O}\bigg(\frac{1}{r^5}\bigg)\,,
\end{align}
with $r=r(\tilde{u})$ given by Eq.~\eqref{eq:r_In_utilde}. In the Schwarzschild limit ($a=0$), only the first bracket survives, and it can be written exactly as
\begin{equation}
\label{eq:rH_Schw_utilde}
r_{\rm H}=\bigg(\frac{p}{1-e^2}-1\bigg)-\frac{e\,p}{1-e^2}\cos\tilde{u}=a_r(1-e_r\cos\tilde{u})\,,
\end{equation}
with $a_r$ and $e_r$ given by the Schwarzschild limit of Eqs.~\eqref{eq:ar_InBL} and~\eqref{eq:er_InBL}; hence $\tilde{u}=u$, and $\chi(u)$ keeps its Keplerian form~\cite{Munna:2020iju}. For Kerr, the spin-dependent terms in Eq.~\eqref{eq:rH_In_utilde} depend on $\tilde{u}$ through $1/r\propto(1-e\cos\tilde{u})^{-1}$, which is not linear in $\cos\tilde{u}$ and cannot be fully absorbed into $a_r$ and $e_r$; they therefore make $\tilde{u}$ differ from $u$. Since the radial relation contains only even powers of $a$, so does this difference: relative to the Newtonian term, the $a^2$ corrections first enter at order $a^2/p^2$ (2PN) and the $a^4$ corrections at order $a^4/p^4$ (4PN), while $a^6$ terms would first enter at 6PN and are not needed here. To determine the leading $a^2$ correction, we start from the ansatz
\begin{align}
\label{eq:chiSpin_ansatz}
    \chi = 2 \arctan \bigg[\sqrt{\frac{1+e}{1-e}}\tan \bigg(\frac{u}{2} + \frac{a^2}{p^2}\, \delta u \bigg)  \bigg],
\end{align}
where $\delta u$ is a function of $e$ and $u$. Proceeding as in the Schwarzschild case, with this ansatz in place of Eq.~\eqref{eq:chi_In_utilde}, and requiring the result to take the form $r_{\rm H}=a_r(1-e_r\cos u)$, now with the full spin-dependent $a_r$ and $e_r$ of Eqs.~\eqref{eq:ar_InBL} and~\eqref{eq:er_InBL}, through order $a^2/p^2$, yields
\begin{equation}
\label{eq:deltau}
\delta u=\frac{e(1-e^2)\sin u}{4(1-e\cos u)}\,.
\end{equation}
Repeating these steps order by order in $1/p$ and in the spin, with further correction terms added to the argument of the tangent in Eq.~\eqref{eq:chiSpin_ansatz} at each order, determines all corrections, with coefficients exact in $e$. The resulting relation, including all spin corrections through 5PN order, is
\begin{widetext}
\begin{align}
\label{eq:chiSpin_expanded}
    \chi &= 2 \arctan \bigg[\sqrt{\frac{1+e}{1-e}}\tan \bigg\{\frac{u}{2} + \frac{e(1-e^2)\sin u}{1-e\cos u} \bigg( \frac{a^2}{4p^2} + \frac{a^2(3-e^2-2e\cos u)}{4p^3(1-e\cos u)} \nonumber\\
    & + \frac{2a^2\big[3(4-e^2+e^4)-16e\cos u+e^2(3+e^2)\cos 2u\big] - a^4\big[2(2+e^2)-e(7+e^2)\cos u+e^2(1+e^2)\cos 2u\big]}{16p^4(1-e\cos u)^2} \nonumber\\
    & + \frac{4a^2\big[20+5e^2+18e^4-3e^6-2e(20+7e^2+3e^4)\cos u+e^2(15+10e^2-e^4)\cos 2u-2e^3(1+e^2)\cos 3u\big]}{32p^5(1-e\cos u)^3} \nonumber\\
    & - \frac{a^4\big[40+57e^2+22e^4+e^6-4e(25+17e^2+3e^4)\cos u+e^2(35+42e^2-5e^4)\cos 2u-4e^3(1+2e^2)\cos 3u\big]}{32p^5(1-e\cos u)^3}\bigg) \nonumber \\
    & + \mathcal{O}\bigg(\frac{1}{p^6}\bigg) \bigg\}\bigg]\,.
\end{align}
\end{widetext}
Having obtained the relation $\chi(u)$, we write $dt_{\rm H}/du=(dt/d\chi)(d\chi/du)$ using Eq.~\eqref{eq:dtaubydchi_and_dtbydchi}, substituting for $\chi$ and $d\chi/du$ from Eq.~\eqref{eq:chiSpin_expanded}, and expand the result in $1/p$ through relative 5PN order, i.e., through $\mathcal{O}(p^{-7/2})$, keeping the exact dependence on $e$; the first few terms are
\begin{widetext}
\begin{align}
\label{eq:dtbydu_finalExpanded}
    \frac{dt_{\rm H}}{du} &= \frac{p^{3/2}(1-e\cos u)}{(1-e^2)^{3/2}}+\frac{3\sqrt{p}}{\sqrt{1-e^2}} - \frac{a(3-e\cos u)}{\sqrt{1-e^2}} + \frac{27-13e^2+3a^2-(16+3a^2)e\cos u+2e^2\cos 2u}{2\sqrt{p}\sqrt{1-e^2}(1-e\cos u)} \nonumber \\
    & - \frac{a\big[66-e^2+e^4-e(116-23e^2)\cos u+3e^2(11-e^2)\cos 2u-3e^3\cos 3u\big]}{2p\sqrt{1-e^2}(1-e\cos u)^2} + \frac{1}{4p^{3/2}\sqrt{1-e^2}(1-e\cos u)^2}\Big[270 \nonumber \\
    & -152e^2+58e^4+a^2(134-5e^2-e^4) - e\big\{8(44-13e^2)+a^2(236-57e^2)\big\}\cos u + e^2\big\{92-12e^2 \nonumber \\
    & +a^2(65-9e^2)\big\}\cos 2u - (8+5a^2)e^3\cos 3u\Big] + \cdots + \mathcal{O}\bigg(\frac{1}{p^4}\bigg)\,.
\end{align}
\end{widetext}
The higher-order terms follow directly from Eqs.~\eqref{eq:dtaubydchi_and_dtbydchi} and~\eqref{eq:chiSpin_expanded}. 
Each term in Eq.~\eqref{eq:dtbydu_finalExpanded} has the form $\mathcal{P}(\cos u)/(1-e\cos u)^n$, with $\mathcal{P}$ a polynomial in $\cos u$ whose coefficients depend on $e$ and $a$, and $n\geq0$. Integrating these terms gives contributions linear in $u$, contributions linear in the angle
\begin{equation}
\label{eq:chis_def}
\chi_{\rm s}(u)\equiv2\arctan\bigg[\sqrt{\frac{1+e}{1-e}}\tan\frac{u}{2}\bigg],
\end{equation}
which arise from
\begin{equation}
\label{eq:int_chis}
\int\frac{du}{1-e\cos u}=\frac{\chi_{\rm s}}{\sqrt{1-e^2}}\,,
\end{equation}
and periodic terms. Here $\chi_{\rm s}$, the spin-independent part of $\chi(u)$ in Eq.~\eqref{eq:chiSpin_expanded}, plays the role of the Newtonian true anomaly, but with the Darwin eccentricity $e$. The periodic terms are sines of multiples of $u$ and terms of the form $\sin u\,\mathcal{P}(\cos u)/(1-e\cos u)^n$. With $w\equiv1-e\cos u$ and $\cos u=(1-w)/e$ in $\mathcal{P}$, the latter split into terms $\sin u\,w^\ell$, $\ell\geq0$, which by product-to-sum identities are sums of $\sin mu$, and terms $\sin u/w^n$, $n\geq1$, which follow from the Keplerian relations
\begin{equation}
\label{eq:chis_identities}
\sin\chi_{\rm s}=\frac{\sqrt{1-e^2}\,\sin u}{1-e\cos u}\,,\qquad \cos\chi_{\rm s}=\frac{\cos u-e}{1-e\cos u}\,,
\end{equation}
as finite sums of $\sin m\chi_{\rm s}$ with $m\leq n$; for example,
\begin{subequations}
\label{eq:sinu_over_w}
\begin{align}
\frac{\sin u}{1-e\cos u}&=\frac{\sin\chi_{\rm s}}{\sqrt{1-e^2}}\,,\\
\frac{\sin u}{(1-e\cos u)^2}&=\frac{2\sin\chi_{\rm s}+e\sin2\chi_{\rm s}}{2(1-e^2)^{3/2}}\,.
\end{align}
\end{subequations}
Collecting all contributions, we find that, at each PN order considered here, all harmonics $\sin mu$ with $m\geq2$ cancel, leaving a single term proportional to $\sin u$, while the harmonics $\sin m\chi_{\rm s}$ remain. Through 5PN order, i.e., through $\mathcal{O}(p^{-7/2})$, this gives $t_{\rm H}(u)$ in the form
\begin{widetext}
\begin{align}
\label{eq:tinu_expanded}
    t_{\rm H}(u) &= \frac{p^{3/2}(u-e\sin u)}{(1-e^2)^{3/2}} + \frac{3\sqrt{p}\,u}{\sqrt{1-e^2}} - \frac{a(3u-e\sin u)}{\sqrt{1-e^2}} + \frac{3(4+a^2)u+15\sqrt{1-e^2}\,\chi_{\rm s}-4e\sin u}{2\sqrt{p}\sqrt{1-e^2}} \nonumber \\
    & - \frac{a\big[3(7-e^2)u+12\sqrt{1-e^2}\,\chi_{\rm s}-6e\sin u+2e\sqrt{1-e^2}\sin\chi_{\rm s}\big]}{p\sqrt{1-e^2}} + \frac{1}{2p^{3/2}\sqrt{1-e^2}}\Big[3(4+3a^2)(5-e^2)u \nonumber\\
    & +(75+22a^2)\sqrt{1-e^2}\,\chi_{\rm s}-2(8+5a^2)e\sin u+(35+4a^2)e\sqrt{1-e^2}\sin\chi_{\rm s}\Big] - \frac{a}{2p^2\sqrt{1-e^2}}\Big[\big\{240-60e^2 \nonumber\\
    & +a^2(21-9e^2)\big\}u +3(91-3e^2+4a^2)\sqrt{1-e^2}\,\chi_{\rm s}-4(15+a^2)e\sin u+2(51+a^2)e\sqrt{1-e^2}\sin\chi_{\rm s} \nonumber \\
    & +3e^2\sqrt{1-e^2}\sin 2\chi_{\rm s}\Big] + \cdots + \mathcal{O}\bigg(\frac{1}{p^4}\bigg)\,.
\end{align}
\end{widetext}
The full expression for $t_{\rm H}(u)$ through 5PN order is provided in the Supplemental Material~\cite{Laxman:2026QKsuppl}. Multiplying Eq.~\eqref{eq:tinu_expanded} by $\omega_r=\Omega_r$, obtained from Eq.~\eqref{eq:radialfreqn_BHP} through 5PN order (see also the Supplemental Material), yields the Kepler equation in terms of the Darwin parameters; since $\omega_r$ depends only on $p$, $e$, and $a$, this multiplication leaves the structure of Eq.~\eqref{eq:tinu_expanded} unchanged,
\begin{widetext}
 \begin{align}
 \label{eq:ell_BHPfinal}
     \omega_r t_{\rm H} &= u - e_t\sin u + f_{t_{\chi_{\rm s}}} \sin \chi_{\rm s} + g_{t_{\chi_{\rm s}}}(\chi_{\rm s}-u) + i_{t_{\chi_{\rm s}}} \sin 2\chi_{\rm s} + h_{t_{\chi_{\rm s}}} \sin 3\chi_{\rm s}\,,
 \end{align}
 \end{widetext}
where $f_{t_{\chi_{\rm s}}}$, $g_{t_{\chi_{\rm s}}}$, $i_{t_{\chi_{\rm s}}}$, and $h_{t_{\chi_{\rm s}}}$ are the counterparts of the QK functions $f_t$, $g_t$, $i_t$, and $h_t$ of Eq.~\eqref{eq:PN_qk_eqns}, multiplying functions of $\chi_{\rm s}$ instead of $V$, and are given by
\begin{widetext}
\begin{subequations}
\label{ell_BHPfinal_coeff}
\begin{align}
    f_{t_{\chi_{\rm s}}} &= -\frac{1}{32} e (1-e^2)^{3/2}\bigg\{\frac{64 a}{p^{5/2}} -\frac{16 \big(35+4a^2\big)}{p^3} + \frac{32a\big(45+6e^2+a^2\big)}{p^{7/2}} -\frac{4\big[70 \big(11+6 e^2\big)+a^2\big(538+96 e^2\big)+3a^4\big]}{p^4} \nonumber\\
    & - \frac{8a}{p^{9/2}\sqrt{1-e^2}} \bigg[4 \big(15-(503+68 a^2)\sqrt{1-e^2}\big) - \big(120+(701+39 a^2)\sqrt{1-e^2}\big)e^2 + 12\big(5-6\sqrt{1-e^2}\big) e^4\bigg] \nonumber\\
    & -\frac{1}{p^5\sqrt{1-e^2}}\bigg[-7 \big(600-3516 \sqrt{1-e^2}-\big(1200+1217 \sqrt{1-e^2}\big)e^2+120 \big(5-6\sqrt{1-e^2}\big) e^4\big)- 4a^2 \big(312 \nonumber\\
    & -9994 \sqrt{1-e^2}-3\big(208+825\sqrt{1-e^2}\big) e^2+24\big(13-16 \sqrt{1-e^2}\big) e^4\big)+4a^4 \big(371+29 e^2\big) \sqrt{1-e^2}\bigg] + \mathcal{O}\bigg(\frac{1}{p^{11/2}}\bigg) \bigg\}\,,
\end{align}
\begin{align}
    g_{t_{\chi_{\rm s}}} &= \frac{1}{16}(1-e^2)^{3/2}\bigg\{\frac{120}{p^2} -\frac{192 a}{p^{5/2}} + \frac{8 \big(30+45e^2+22a^2\big)}{p^3} - \frac{96 a  \big(13+9 e^2+a^2\big)}{p^{7/2}} - \frac{3}{p^4\sqrt{1-e^2}}\bigg[ 6 \big( 50 \nonumber\\
    & - 123 \sqrt{1 - e^2} \big) - 5 \big( 120 + 29 \sqrt{1 - e^2} \big) e^2 + 60 \big( 5 - 6 \sqrt{1 - e^2} \big) e^4 - 8 a^2 \big( 100 + 41 e^2 \big) \sqrt{1 - e^2} - 8 a^4 \sqrt{1 - e^2} \bigg] \nonumber \\
    & +\frac{48 a}{p^{9/2}\sqrt{1-e^2}}\bigg[ 12 \big( 5 - 19 \sqrt{1 - e^2} \big) - 8 \big( 15 + 11 \sqrt{1 - e^2} \big) e^2 + 3 \big( 20 - 23 \sqrt{1 - e^2} \big) e^4 - 4 a^2 \big( 13 + 3 e^2 \big) \sqrt{1 - e^2} \bigg] \nonumber\\
    & - \frac{3}{p^5\sqrt{1-e^2}}\bigg[ 24 \big( 50 - 147 \sqrt{1 - e^2} \big) - 8 \big( 75 + 439 \sqrt{1 - e^2} \big) e^2 - 15 \big( 160 - 11 \sqrt{1 - e^2} \big) e^4 + 360 \big( 5 - 3 \sqrt{1 - e^2} \big) e^6 \nonumber\\
    & + 4 a^2 \big( 412 - 2214 \sqrt{1 - e^2} - (824 + 791 \sqrt{1 - e^2}) e^2 + (412 - 414 \sqrt{1 - e^2}) e^4 \big) - 8 a^4 \big( 62 + 5 e^2 \big) \sqrt{1 - e^2} \bigg] \nonumber \\
    & + \mathcal{O}\bigg(\frac{1}{p^{11/2}}\bigg)  \bigg\}\,,
\end{align}
\begin{align}
    i_{t_{\chi_{\rm s}}} &= -\frac{1}{32} e^2 \left(1-e^2\right)^{3/2} \bigg\{\frac{48 a}{p^{7/2}} -\frac{315+92 a^2}{p^4} + \frac{16a \big(6 a^2+9 e^2+76\big)}{p^{9/2}} - \frac{1}{p^5}\big(2814 + 945 e^2 + 140 a^2 \big( 20 + 3 e^2 \big) \nonumber\\
    &  + 86 a^4 \big) + \mathcal{O}\bigg(\frac{1}{p^{11/2}}\bigg) \bigg\}\,,
\end{align}
\begin{align}
    h_{t_{\chi_{\rm s}}} &= -\frac{1}{96} e^3 \left(1-e^2\right)^{3/2} \bigg\{\frac{8 a \left(a^2+15\right)}{p^{9/2}} - \frac{693 + 348 a^2 + 12 a^4}{p^5} + \mathcal{O}\bigg(\frac{1}{p^{11/2}}\bigg) \bigg\}\,,
\end{align}
\end{subequations}
\end{widetext}
and the time eccentricity, the coefficient of the only $\sin u$ term, is
\begin{widetext}
\begin{align}
\label{eq:etIneb_5PNe10}
e_t &= e\bigg[1-(1-e^2)\bigg\{\frac{3}{p}-\frac{2a}{p^{3/2}}-\frac{1}{2p^2}\Big[10-18e^2-15\sqrt{1-e^2}-3a^2\Big]-\frac{12a}{p^{5/2}}\big(e^2+\sqrt{1-e^2}\big) +\frac{1}{2p^3}\Big[38-60e^2 \nonumber\\
&+54e^4-(15-90e^2)\sqrt{1-e^2}+a^2\big(5+21e^2+22\sqrt{1-e^2}\big)\Big] -\frac{1}{p^{7/2}}\Big[a\Big(30-24e^2+54e^4+(27+105e^2)\sqrt{1-e^2}\Big) \nonumber\\
&+a^3\big(1+3e^2+6\sqrt{1-e^2}\big)\Big]-\frac{1}{16p^4}\Big[4(309-1006e^2+765e^4-324e^6)-3\sqrt{1-e^2}\,(698-535e^2+1080e^4) \nonumber\\
&-4a^2\Big(136-54e^2+246e^4+(327+519e^2)\sqrt{1-e^2}\Big)+2a^4\big(7-3e^2-12\sqrt{1-e^2}\big)\Big] -\frac{1}{p^{9/2}}\Big[a\Big(-152+600e^2 \nonumber\\
&-384e^4+216e^6+(480+63e^2+612e^4)\sqrt{1-e^2}\Big)+a^3\Big(18-12e^2+34e^4+(98+94e^2)\sqrt{1-e^2}\Big)\Big]+\frac{1}{16p^5}\Big[4(299 \nonumber\\
&-2839e^2+6777e^4-4185e^6+972e^8)+3\sqrt{1-e^2}\,(954+6731e^2-4050e^4+4320e^6)-4a^2\Big(836-3442e^2+2040e^4 \nonumber\\
&-1242e^6-(4273+2150e^2+3834e^4)\sqrt{1-e^2}\Big)-2a^4\Big(-25+130e^2-81e^4-(480+324e^2)\sqrt{1-e^2}\Big)\Big]\bigg\}\nonumber\\
& +\mathcal{O}\bigg(\frac{1}{p^{11/2}}\bigg)\,\bigg].
\end{align}
\end{widetext}
In the Schwarzschild limit $(a=0)$, Eq.~\eqref{eq:etIneb_5PNe10} for $e_t$ reduces to the result of Ref.~\cite{Munna:2020iju}. In Sec.~\ref{sec:final_results}, we give $a_r$, $e_r$, and $e_t$ in terms of the energy and angular momentum variables $\varepsilon$ and $j$. Since $\chi_{\rm s}$ is not the QK true anomaly $V$, the functions $f_{t_{\chi_{\rm s}}}$, $g_{t_{\chi_{\rm s}}}$, $i_{t_{\chi_{\rm s}}}$, and $h_{t_{\chi_{\rm s}}}$ are not yet the QK functions $f_t$, $g_t$, $i_t$, and $h_t$. These follow in Sec.~\ref{sec:azimuthal_in_QK}, once the azimuthal eccentricity $e_\varphi$, and hence $V(u)$, is known, by re-expressing the terms in $\chi_{\rm s}$ in terms of $V$. Since this produces only terms in $V$ and in sines of multiples of $V$, and no additional $\sin u$ term, $e_t$ in Eq.~\eqref{eq:etIneb_5PNe10} is already the QK time eccentricity.
%%%%%%%%%%%%%%%%%%%%%%%%%%%%%%%%%%%%%%%%%%%%%%%%%%%%%%%%%%%%%%%%
%%%%%%%%%%%%%%%%%%%%%%%%%%%%%%%%%%%%%%%%%%%%%%%%%%%%%%%%%%%%%%%% 
\section{Azimuthal motion and the quasi-Keplerian parametrization}
\label{sec:azimuthal_in_QK}
Having obtained $a_r$, $e_r$, and $e_t$, we now turn to the azimuthal motion. In this section we derive the azimuthal eccentricity $e_\varphi$ and the parametrizing functions of the azimuthal equation, and, once $e_\varphi$ is known, the parametrizing functions of the Kepler equation. As in Sec.~\ref{sec:QK_radial}, two ingredients carry over directly from the Darwin description. First, since the azimuthal coordinate is the same in the BL and harmonic systems, $\varphi_{\rm H}=\varphi$ [Eq.~\eqref{eq:coordinate_conv}], the Darwin expression for $d\varphi/d\chi$, Eq.~\eqref{eq:dphibydchi}, also gives $d\varphi_{\rm H}/d\chi$. Second, the radial period is the same in the Darwin and QK descriptions ($\omega_r=\Omega_r$; Sec.~\ref{sec:QK_radial}), and, since their periastron passages coincide ($\chi=0$ and $2\pi$ correspond to $u=0$ and $2\pi$), so is the angle swept by the azimuthal coordinate during one radial period. Hence the QK azimuthal frequency $\omega_\varphi$ coincides with the Darwin one, $\Omega_\varphi$ of Eq.~\eqref{eq:AzimuthalFreq_BHP}, and thus the QK periastron advance parameter with the Darwin one, $1+k=\omega_\varphi/\omega_r=\Omega_\varphi/\Omega_r=K$. What does not carry over is again the anomaly: we use the relation $\chi(u)$, Eq.~\eqref{eq:chiSpin_expanded}, to write $d\varphi_{\rm H}/du=(d\varphi/d\chi)(d\chi/du)$ in terms of $u$, and expand the result in $1/p$ through relative 5PN order, i.e., through $\mathcal{O}(p^{-5})$, keeping the exact dependence on $e$; the first few terms are
\begin{widetext}
\begin{align}
\label{eq:dphiBL_In_dphiH}
    \frac{d\varphi_{\rm H}}{du} &= \frac{\sqrt{1-e^2}}{1-e\cos u}\bigg\{1 + \frac{3-e^2-2e\cos u}{p(1-e\cos u)} - \frac{4a}{p^{3/2}} + \frac{1}{p^2}\bigg[\frac{3(3-e^2-2e\cos u)^2}{2(1-e\cos u)^2} + \frac{a^2(3+e^2-4e\cos u)}{2(1-e\cos u)}\bigg] \nonumber\\
    & - \frac{4a(9-5e^2-4e\cos u)}{p^{5/2}(1-e\cos u)} + \frac{1}{p^3}\bigg[\frac{5(3-e^2-2e\cos u)^3}{2(1-e\cos u)^3} \nonumber \\
    & + \frac{a^2\big\{75-39e^2-e(105-58e^2+e^4)\cos u+e^2(17-5e^2)\cos 2u\big\}}{2(1-e\cos u)^2}\bigg] + \cdots + \mathcal{O}\bigg(\frac{1}{p^{11/2}}\bigg)\bigg\}\,.
\end{align}
\end{widetext}
The higher-order terms follow directly from Eqs.~\eqref{eq:dphibydchi} and~\eqref{eq:chiSpin_expanded}. Integrating with respect to $u$ and dividing by $1+k=K$, whose expansion in $1/p$ is provided in the Supplemental Material~\cite{Laxman:2026QKsuppl}, gives $\varphi_{\rm H}(u)/(1+k)$. Unlike $t_{\rm H}(u)$, this expression is not reduced further in terms of $u$, since the azimuthal equation in Eq.~\eqref{eq:PN_qk_eqns} is written in terms of $V$; instead, we substitute $u(V)$ directly. To do so, we use the inverse of the Keplerian relation $V(u)$ of Eq.~\eqref{eq:PN_qk_eqns},
\begin{equation}
\label{eq:u_In_V}
u(V)=2\arctan\bigg[\sqrt{\frac{1-e_\varphi}{1+e_\varphi}}\tan\frac{V}{2}\bigg].
\end{equation}
At leading order, this substitution with $e_\varphi=e$ gives $\varphi_{\rm H}/(1+k)=V$. Beyond leading order, we therefore take for the azimuthal eccentricity the ansatz
\begin{align}
\label{eq:ephi_ansatz}
    e_\varphi = e\bigg[1+\sum_{n=2}^{10}\alpha_n(e,a)\,p^{-n/2}\bigg],
\end{align}
i.e., a series in $1/p$ through relative 5PN order whose coefficients depend on $e$ and $a$. Substituting $u(V)$ into $\varphi_{\rm H}/(1+k)$ and expanding in $1/p$, we fix the coefficients $\alpha_n$ order by order by requiring that the $\sin V$ term vanish, as dictated by the azimuthal equation in Eq.~\eqref{eq:PN_qk_eqns} and the definition of $e_\varphi$ (Sec.~\ref{subsec:QK_in_harmonic}). This gives
\begin{widetext}
\begin{align}
\label{eq:ephi_Inebvb}
    e_{\varphi} &= e\bigg[1+(1-e^2)\bigg\{\frac{1}{p}-\frac{1}{2p^2}\big[a^2+2(-6+e^2)\big] - \frac{16a}{p^{5/2}}+\frac{1}{2p^3}\big[(45+e^2)a^2+2(36-11 e^2+e^4)\big]-\frac{16a}{p^{7/2}}\big[a^2 \nonumber \\
    & +2(5-e^2)\big]-\frac{1}{32p^4}\big[4a^2(-2584+421e^2+4e^4)-a^4(144+5e^2)+32(-216+90 e^2-16 e^4+e^6)\big] - \frac{2a}{p^{9/2}}\big[a^2(176 \nonumber \\
    & -27 e^2)+4(160-55e^2+6e^4)\big] +\frac{1}{32p^5}\big[4a^2(27272-8639 e^2 +653 e^4+4e^6)+a^4(6736-1261 e^2-5 e^4)+32(1296 \nonumber \\
    & -648 e^2+170 e^4-21 e^6+e^8)\big] \bigg\}\bigg]+\mathcal{O}\bigg(\frac{1}{p^{11/2}}\bigg)\,,
\end{align}
\end{widetext}
which, in the Schwarzschild limit $(a=0)$, reduces to the result of Ref.~\cite{Munna:2020iju} through 5PN order. With $e_\varphi$ so determined, the remaining terms in $\varphi_{\rm H}/(1+k)$ are sines of multiples of $V$, and the azimuthal motion takes the QK form of Eq.~\eqref{eq:PN_qk_eqns},
\begin{widetext}
\begin{align}
\label{eq:phiHByK_finalStructure}
    \varphi_{\rm H}/(1+k) &= V + f_{\varphi}\sin 2V + g_{\varphi}\sin 3V + i_{\varphi}\sin 4V\,,
\end{align}
where
\begin{subequations}
\label{eq:phiHByK_coeffn}
\begin{align}
    f_{\varphi} &= e^2\bigg\{\frac{1}{8p^2}+\frac{3\big(2+a^2\big)}{4p^3}-\frac{a(8+a^2)}{p^{7/2}} + \frac{1}{p^4}\bigg[\frac{27}{2}+\frac{109}{4}a^2+\frac{a^4}{2}+ \frac{5 e^2}{16} \bigg] - \frac{4a(26 +11 a^2)}{p^{9/2}} + \frac{1}{p^5}\bigg[108+\frac{751}{2}a^2 \nonumber \\
    & +\frac{143}{4}a^4+\bigg(\frac{15}{2}-\frac{11}{4}a^2-\frac{5}{4}a^4\bigg) e^2\bigg]\bigg\} + \mathcal{O}\bigg(\frac{1}{p^{11/2}}\bigg)\,, \\
    g_{\varphi} &= a e^3\bigg\{\frac{a\big(12+a^2\big)}{32p^4} - \frac{2\big(4+3a^2\big)}{3p^{9/2}}+ \frac{a}{32p^5}\Big[612+103a^2+\big(a^2-4\big)e^2\Big]\bigg\} + \mathcal{O}\bigg(\frac{1}{p^{11/2}}\bigg)\,, \\
    i_{\varphi} &= e^4\bigg[\frac{3-4a^2}{256p^4}+\frac{18+17a^2+6a^4}{64p^5}\bigg] + \mathcal{O}\bigg(\frac{1}{p^{11/2}}\bigg)\,.
\end{align}
\end{subequations}
\end{widetext}
No higher harmonics appear through relative 5PN order. In the Schwarzschild limit $(a=0)$, these expressions reduce to the results of Ref.~\cite{Munna:2020iju}; since $g_\varphi$ arises purely from the spin of the primary, it vanishes in this limit, and so does the $\sin 3V$ term in Eq.~\eqref{eq:phiHByK_finalStructure}.\footnote{Reference~\cite{Munna:2020iju} does not list $(f_\varphi, g_\varphi, i_\varphi)$ separately; they are obtained there as the coefficients of the corresponding terms in the azimuthal equation written in terms of the true anomaly [Eq.~(A2) of Ref.~\cite{Munna:2020iju}].}

With $e_\varphi$ known, we finally write the Kepler equation, Eq.~\eqref{eq:ell_BHPfinal}, in terms of the true anomaly $V$ by substituting $u(V)$, Eq.~\eqref{eq:u_In_V}, into $\chi_{\rm s}$ and expanding in $1/p$. This yields the Kepler equation in the QK form of Eq.~\eqref{eq:PN_qk_eqns},
\begin{widetext}
\begin{align}
\label{eq:ell_QKfinal}
     \omega_r t_{\rm H} &= u - e_t\sin u + f_{t} \sin V + g_{t}(V-u) + i_{t} \sin 2V + h_{t} \sin 3V\,,
\end{align}
where
\begin{subequations}
\label{eq:ell_QKfinal_coeff}
\begin{align}
f_{t} &= e(1-e^2)^{3/2}\bigg\{-\frac{2a}{p^{5/2}}+\frac{2(5+a^2)}{p^3}-\frac{a\big[3(11+2e^2)+a^2\big]}{p^{7/2}}+\frac{1}{p^4}\Big[\frac{145}{4}+30e^2+12a^2(5+e^2)+\frac{3}{8}a^4\Big] \nonumber\\
&-\frac{1}{p^{9/2}}\Big[a\Big(233+\frac{489}{4}e^2+18e^4\Big)+a^3\Big(68+\frac{39}{4}e^2\Big)\Big]+\frac{1}{p^5}\Big[\frac{1083}{4}+\frac{801}{8}e^2+90e^4+a^2\Big(680+\frac{1061}{4}e^2+48e^4\Big) \nonumber\\
&+\frac{a^4}{8}(403+29e^2)\Big]\bigg\}+3e(1-e^2)^3\bigg[\frac{5a}{p^{9/2}}-\frac{25+13a^2}{p^5}\bigg] + \mathcal{O}\bigg(\frac{1}{p^{11/2}}\bigg)\,,\\
i_{t} &= e^2(1-e^2)^{3/2}\bigg\{-\frac{a}{2p^{7/2}}+\frac{1}{p^4}\Big(\frac{95}{32}+\frac{15}{8}a^2\Big)-\frac{1}{p^{9/2}}\Big[\frac{a}{2}(25+3e^2)+3a^3\Big]+\frac{1}{p^5}\Big[\frac{217}{16}+\frac{285}{32}e^2+\frac{a^2}{8}(297+57e^2) \nonumber \\
& +3a^4\Big]\bigg\} + \mathcal{O}\bigg(\frac{1}{p^{11/2}}\bigg)\,,\\
h_{t} &= e^3(1-e^2)^{3/2}\bigg\{-\frac{a(3+a^2)}{12p^{9/2}}+\frac{(1+a^2)(9+a^2)}{8p^5}\bigg\} + \mathcal{O}\bigg(\frac{1}{p^{11/2}}\bigg)\,.
\end{align}
\end{subequations}
\end{widetext}
Again, no higher harmonics appear through relative 5PN order. The coefficient of $(V-u)$ in Eq.~\eqref{eq:ell_QKfinal} is the same as that of $(\chi_{\rm s}-u)$ in Eq.~\eqref{eq:ell_BHPfinal}, $g_t=g_{t_{\chi_{\rm s}}}$, given in Eq.~\eqref{ell_BHPfinal_coeff}. This follows from writing the corresponding term of Eq.~\eqref{eq:ell_BHPfinal} as
\begin{equation}
\label{eq:gt_split}
g_{t_{\chi_{\rm s}}}(\chi_{\rm s}-u)=g_{t_{\chi_{\rm s}}}(\chi_{\rm s}-V)+g_{t_{\chi_{\rm s}}}(V-u)\,,
\end{equation}
where, with $\chi_{\rm s}$ expressed in terms of $V$ through Eq.~\eqref{eq:u_In_V} and $e_\varphi$ of Eq.~\eqref{eq:ephi_Inebvb}, $\chi_{\rm s}-V$ contains only sines of multiples of $V$; the $\sin m\chi_{\rm s}$ terms of Eq.~\eqref{eq:ell_BHPfinal} likewise yield only such sines. For the same reason, no additional $\sin u$ term is generated, so that $e_t$ is still given by Eq.~\eqref{eq:etIneb_5PNe10}. In the Schwarzschild limit $(a=0)$, $f_t$, $g_t$, $i_t$, and $h_t$ reduce to the results of Ref.~\cite{Munna:2020iju}.\footnote{As for the azimuthal functions, Ref.~\cite{Munna:2020iju} does not list $(f_t, g_t, i_t, h_t)$ separately; they are obtained there as the coefficients of the corresponding terms in the Kepler equation written in terms of the true anomaly [Eq.~(A1) of Ref.~\cite{Munna:2020iju}], where the coefficients of $\sin 2V$ and $\sin 3V$ are denoted by $h_t$ and $i_t$, respectively; here we use the labeling of Eq.~\eqref{eq:PN_qk_eqns}, in which $i_t$ multiplies $\sin 2V$ and $h_t$ multiplies $\sin 3V$.} The QK orbital elements derived above are expressed in terms of the energy and angular momentum variables $\varepsilon$ and $j$ in Sec.~\ref{sec:final_results}, and the parametrizing functions in Appendix~\ref{App:A}.
%%%%%%%%%%%%%%%%%%%%%%%%%%%%%%%%%%%%%%%%%%%%%%%%%%%%%%%%%%%%%%%%
%%%%%%%%%%%%%%%%%%%%%%%%%%%%%%%%%%%%%%%%%%%%%%%%%%%%%%%%%%%%%%%%
\section{Quasi-Keplerian elements in post-Newtonian variables}
\label{sec:final_results}
In this section we express the QK orbital elements in terms of the energy and angular momentum variables $\varepsilon$ and $j$ introduced in Sec.~\ref{subsec:darwin_In_BL}, which in the test-mass limit equal $-2E$ and $-2Eh^2$, with $E$ and $h$ the reduced binding energy and orbital angular momentum used in PN theory~\cite{Memmesheimer:2004cv,Arun:2007sg,Henry:2023tka}.\footnote{For completeness, here we give the full expressions, including the nonspinning terms. All orbital elements and parametrizing functions, in terms of both $(p,e)$ and $(\varepsilon,j)$, are also provided in the Supplemental Material~\cite{Laxman:2026QKsuppl}.}
To obtain the conversion, we solve Eqs.~\eqref{eq:En2Inep} and~\eqref{eq:EnInep} for $\mathcal{E}$ and $\hat{\mathcal{L}}$ as series in $1/p$, with coefficients exact in $e$ and $a$, and form $\varepsilon=2(1-\mathcal{E})$ and $j=\varepsilon\mathcal{L}^2$, with $\mathcal{L}=\hat{\mathcal{L}}+a\mathcal{E}$. Inverting these two series to relative 5PN order gives $p$ and $e^2$ in terms of $\varepsilon$ and $j$:
\begin{widetext}
\begin{subequations}
\label{eq:pande_InEandJ}
\begin{align}
    p &= \frac{j}{\varepsilon}+(j-4)+a\left(\frac{8}{\sqrt{j}}-2 \sqrt{j}\right)\sqrt{\varepsilon}+ \bigg[4-\frac{16}{j}+\frac{3j}{4}+a^2 \left(2-\frac{4}{j}\right)\bigg]\varepsilon+a \bigg[-\frac{20}{\sqrt{j}}+\frac{64}{j^{3/2}}-\frac{5 \sqrt{j}}{2}\bigg]\varepsilon^{3/2} \nonumber \\
    & + \bigg[3-\frac{128}{j^2}+\frac{48}{j}+\frac{j}{2}+a^2\bigg(\frac{9}{2}-\frac{96}{j^2}+\frac{32}{j}\bigg)\bigg]\varepsilon^2 +  a\bigg[\frac{768}{j^{5/2}}-\frac{320}{j^{3/2}}-\frac{12}{\sqrt{j}}-\frac{9 \sqrt{j}}{4}+a^2 \bigg(\frac{64}{j^{5/2}}-\frac{24}{j^{3/2}}-\frac{4}{\sqrt{j}}\bigg)\bigg]\varepsilon^{5/2} \nonumber \\
    & + \bigg[ \bigg( 2 - \frac{1280}{j^3} + \frac{640}{j^2} - \frac{12}{j} + \frac{5j}{16} \bigg) + a^2 \bigg( \frac{11}{2} - \frac{1920}{j^3} + \frac{864}{j^2} + \frac{20}{j} \bigg) - a^4 \bigg( \frac{16}{j^3} - \frac{8}{j^2} - \frac{1}{j} \bigg) \bigg] \varepsilon^3 + a \bigg[ \bigg( \frac{10240}{j^{7/2}} - \frac{5504}{j^{5/2}} \nonumber \\
    & + \frac{216}{j^{3/2}} - \frac{10}{\sqrt{j}} - \frac{7\sqrt{j}}{4} \bigg) + a^2 \bigg( \frac{2560}{j^{7/2}} - \frac{1248}{j^{5/2}} - \frac{14}{j^{3/2}} - \frac{8}{\sqrt{j}} \bigg) \bigg] \varepsilon^{7/2} + \bigg[ \bigg( \frac{5}{4} - \frac{14336}{j^4} + \frac{8960}{j^3} - \frac{800}{j^2} + \frac{3j}{16} \bigg) + a^2 \bigg( \frac{85}{16} \nonumber \\
    & - \frac{35840}{j^4} + \frac{20480}{j^3} - \frac{1128}{j^2} + \frac{26}{j} \bigg) - a^4 \bigg( \frac{1920}{j^4} - \frac{1040}{j^3} + \frac{6}{j^2} - \frac{13}{2j} \bigg) \bigg] \varepsilon^4 + \mathcal{O}(\varepsilon^{9/2})\,, \\
    e^2 &= (1-j)+ \bigg(4-\frac{7j}{4} \bigg)\varepsilon - a \left(\frac{8}{\sqrt{j}}-4 \sqrt{j}\right)\varepsilon^{3/2} -  \bigg[5-\frac{16}{j}+2j+a^2 \bigg(3-\frac{4}{j}\bigg)\bigg]\varepsilon^2 - a \left(\frac{64}{j^{3/2}}-\frac{22}{\sqrt{j}}-8 \sqrt{j}\right)\varepsilon^{5/2} \nonumber\\
    & - \bigg[ \bigg( 10 - \frac{128}{j^2} + \frac{52}{j} + \frac{15j}{8} \bigg) + a^2 \bigg( \frac{29}{2} - \frac{96}{j^2} + \frac{33}{j} \bigg) \bigg] \varepsilon^3 -a \bigg[\bigg( \frac{768}{j^{5/2}} - \frac{336}{j^{3/2}} - \frac{55}{\sqrt{j}} - \frac{41\sqrt{j}}{4} \bigg) + a^2 \bigg( \frac{64}{j^{5/2}} - \frac{24}{j^{3/2}} \nonumber\\
    & - \frac{12}{\sqrt{j}} \bigg) \bigg] \varepsilon^{7/2} - \bigg[ \bigg( \frac{45}{4} - \frac{1280}{j^3} + \frac{672}{j^2} + \frac{40}{j} + \frac{25j}{16} \bigg) + a^2 \bigg( \frac{435}{16} - \frac{1920}{j^3} + \frac{888}{j^2} + \frac{132}{j} \bigg) - a^4 \bigg( \frac{16}{j^3} - \frac{8}{j^2} - \frac{3}{j} \bigg) \bigg] \varepsilon^4 \nonumber \\
    & -a \bigg[ \bigg( \frac{10240}{j^{7/2}} - \frac{5696}{j^{5/2}} - \frac{216}{j^{3/2}} - \frac{75}{\sqrt{j}} - \frac{85\sqrt{j}}{8} \bigg) + a^2 \bigg( \frac{2560}{j^{7/2}} - \frac{1264}{j^{5/2}} - \frac{168}{j^{3/2}} - \frac{41}{\sqrt{j}} \bigg) \bigg] \varepsilon^{9/2} - \bigg[ \bigg( \frac{41}{4} - \frac{14336}{j^4} + \frac{9280}{j^3} \nonumber\\
    & - \frac{320}{j^2} + \frac{35}{j} + \frac{77j}{64} \bigg) + a^2 \bigg( 36 - \frac{35840}{j^4} + \frac{20960}{j^3} + \frac{448}{j^2} + \frac{235}{j} \bigg) - a^4 \bigg( \frac{1920}{j^4} - \frac{1044}{j^3} - \frac{112}{j^2} - \frac{135}{4j} \bigg) \bigg] \varepsilon^5 + \mathcal{O}(\varepsilon^{11/2})\,.
\end{align}
\end{subequations}
In the Schwarzschild limit $(a=0)$, Eqs.~\eqref{eq:pande_InEandJ} reduce to those of Ref.~\cite{Munna:2020iju} through 5PN order. Substituting these relations into the results of Secs.~\ref{sec:QK_radial} and~\ref{sec:azimuthal_in_QK} gives the QK orbital elements in terms of $(\varepsilon,j)$. The semi-major axis follows from Eq.~\eqref{eq:ar_InBL},
\begin{align}
\label{eq:ar_InEj}
    a_r &= \frac{1}{\varepsilon} -\frac{7}{4} +  \frac{2a\sqrt{\varepsilon}}{\sqrt{j}} + \bigg[ \bigg( \frac{1}{16} - \frac{4}{j} \bigg) - \frac{a^2}{2j}  \bigg] \varepsilon + a \bigg( \frac{16}{j^{3/2}} - \frac{1}{\sqrt{j}} \bigg) \varepsilon^{3/2} + \bigg[ \bigg( \frac{1}{64} - \frac{32}{j^2} + \frac{4}{j} \bigg) - a^2 \bigg( \frac{21}{j^2} - \frac{1}{j} \bigg) \bigg] \varepsilon^2 \nonumber\\
    & + a \bigg[ \bigg( \frac{192}{j^{5/2}} - \frac{32}{j^{3/2}} \bigg) + a^2 \bigg( \frac{12}{j^{5/2}} - \frac{1}{j^{3/2}} \bigg) \bigg] \varepsilon^{5/2} + \bigg[ \bigg( \frac{1}{256} - \frac{320}{j^3} + \frac{80}{j^2} - \frac{1}{j} \bigg) - a^2 \bigg( \frac{454}{j^3} - \frac{169}{2j^2} + \frac{1}{4j} \bigg) - a^4 \bigg( \frac{5}{2j^3} \nonumber\\
    & - \frac{3}{8j^2} \bigg) \bigg] \varepsilon^3 + a \bigg[ \bigg( \frac{2560}{j^{7/2}} - \frac{736}{j^{5/2}} + \frac{18}{j^{3/2}} \bigg) + a^2 \bigg( \frac{560}{j^{7/2}} - \frac{118}{j^{5/2}} + \frac{3}{4j^{3/2}} \bigg) \bigg] \varepsilon^{7/2} + \bigg[ \bigg( \frac{1}{1024} - \frac{3584}{j^4} + \frac{1344}{j^3} - \frac{68}{j^2} \bigg) \nonumber\\
    & - a^2 \bigg( \frac{8692}{j^4} - \frac{2730}{j^3} + \frac{705}{8j^2} \bigg) - a^4 \bigg( \frac{385}{j^4} - \frac{195}{2j^3} + \frac{27}{32j^2} \bigg) \bigg] \varepsilon^4 + \mathcal{O}(\varepsilon^{9/2})\,.
\end{align}
For the three eccentricities we give their squares. The radial eccentricity follows from Eq.~\eqref{eq:er_InBL},
\begin{align}
\label{eq:er2_InEj}
    e_r^2 &= (1 - j) + \bigg( 6 - \frac{15j}{4} \bigg) \varepsilon - a \bigg( \frac{8}{\sqrt{j}} - 4\sqrt{j} \bigg) \varepsilon^{3/2} + \bigg[ \bigg( \frac{15}{2} + \frac{16}{j} - 10j \bigg) - a^2 \bigg( 1 - \frac{2}{j} \bigg) \bigg] \varepsilon^2 - a \bigg( \frac{64}{j^{3/2}} - \frac{2}{\sqrt{j}} \nonumber\\
    & - 20\sqrt{j} \bigg) \varepsilon^{5/2} - \bigg[ \bigg( \frac{1}{2} - \frac{128}{j^2} + \frac{12}{j} + \frac{93j}{4} \bigg) + a^2 \bigg( \frac{31}{2} - \frac{84}{j^2} + \frac{45}{2j} \bigg) \bigg] \varepsilon^3 - a \bigg[ \bigg( \frac{768}{j^{5/2}} - \frac{176}{j^{3/2}} - \frac{63}{\sqrt{j}} - \frac{269\sqrt{j}}{4} \bigg) \nonumber\\
    & + a^2 \bigg( \frac{48}{j^{5/2}} - \frac{24}{j^{3/2}} - \frac{4}{\sqrt{j}} \bigg) \bigg] \varepsilon^{7/2} - \bigg[ \bigg( \frac{615}{16} - \frac{1280}{j^3} + \frac{352}{j^2} + \frac{76}{j} + \frac{201j}{4} \bigg) + a^2 \bigg( \frac{1345}{16} - \frac{1816}{j^3} + \frac{631}{j^2} + \frac{159}{j} \bigg) \nonumber \\
    & - a^4 \bigg( \frac{10}{j^3} - \frac{7}{j^2} \bigg) \bigg] \varepsilon^4 - a \bigg[ \bigg( \frac{10240}{j^{7/2}} - \frac{3776}{j^{5/2}} - \frac{616}{j^{3/2}} - \frac{1263}{4\sqrt{j}} - \frac{1515\sqrt{j}}{8} \bigg) + a^2 \bigg( \frac{2240}{j^{7/2}} - \frac{1052}{j^{5/2}} - \frac{148}{j^{3/2}} \nonumber\\
    & - \frac{51}{\sqrt{j}} \bigg) \bigg] \varepsilon^{9/2} - \bigg[ \bigg( \frac{621}{4} - \frac{14336}{j^4} + \frac{6080}{j^3} + \frac{544}{j^2} + \frac{633}{2j} + \frac{1661j}{16} \bigg) + a^2 \bigg( 323 - \frac{34768}{j^4} + \frac{15854}{j^3} + \frac{1695}{j^2} + \frac{6447}{8j} \bigg) \nonumber\\
    & - a^4 \bigg( \frac{1540}{j^4} - \frac{1861}{2j^3} - \frac{77}{2j^2} - \frac{12}{j} \bigg) \bigg] \varepsilon^5 + \mathcal{O}(\varepsilon^{11/2})\,,
\end{align}
the time eccentricity from Eq.~\eqref{eq:etIneb_5PNe10},
\begin{align}
\label{eq:et2_InEj}
e_t^2 &= (1-j) - \left(2-\frac{17 j}{4}\right)\varepsilon -\frac{4 a}{\sqrt{j}}\varepsilon^{3/2} + \bigg[ \frac{3}{2} + \frac{8}{j} - \frac{15}{\sqrt{j}} + 15\sqrt{j} - 14j + \frac{a^2}{j}  \bigg] \varepsilon^2 -a \bigg( 24 + \frac{32}{j^{3/2}} - \frac{24}{j} - \frac{31}{\sqrt{j}} \bigg) \varepsilon^{5/2} \nonumber \\
& + \bigg[ \bigg(\frac{7}{2}+\frac{64}{j^2} - \frac{105}{j^{3/2}} - \frac{66}{j} + \frac{1365}{8\sqrt{j}} - \frac{795\sqrt{j}}{8} + \frac{165j}{4} \bigg) + a^2 \bigg( \frac{42}{j^2} - \frac{22}{j^{3/2}} - \frac{89}{4j} + \frac{22}{\sqrt{j}} \bigg) \bigg] \varepsilon^3 + a \bigg[ \bigg( 177 - \frac{384}{j^{5/2}} + \frac{420}{j^2} \nonumber\\
& + \frac{344}{j^{3/2}} - \frac{483}{j} - \frac{249}{2\sqrt{j}} \bigg) - a^2 \bigg( \frac{24}{j^{5/2}} - \frac{12}{j^2} - \frac{12}{j^{3/2}} + \frac{12}{j} \bigg) \bigg] \varepsilon^{7/2} - \bigg[ \bigg( \frac{3067}{16} - \frac{640}{j^3} + \frac{9009}{8j^{5/2}} + \frac{672}{j^2} - \frac{12879}{8j^{3/2}} - \frac{1795}{4j} \nonumber\\
& + \frac{129645}{128\sqrt{j}} - \frac{56385\sqrt{j}}{128} + \frac{457j}{4} \bigg) - a^2 \bigg( \frac{908}{j^3} - \frac{777}{j^{5/2}} - \frac{1383}{2j^2} + \frac{3239}{4j^{3/2}} + \frac{115}{j} - \frac{773}{4\sqrt{j}} \bigg) - a^4 \bigg( \frac{5}{j^3} - \frac{3}{j^{5/2}} - \frac{3}{j^2} \nonumber\\
& + \frac{3}{j^{3/2}} \bigg) \bigg] \varepsilon^4 - a \bigg[ \bigg( \frac{13161}{16} + \frac{5120}{j^{7/2}} - \frac{6930}{j^3} - \frac{5024}{j^{5/2}} + \frac{17451}{2j^2} + \frac{2208}{j^{3/2}} - \frac{57261}{16j} - \frac{3763}{4\sqrt{j}} \bigg) + a^2 \bigg( \frac{1120}{j^{7/2}} - \frac{840}{j^3} - \frac{774}{j^{5/2}} \nonumber\\
& + \frac{1693}{2j^2} + \frac{88}{j^{3/2}} - \frac{291}{2j} \bigg) \bigg] \varepsilon^{9/2} + \bigg[ \bigg( \frac{3207}{2} + \frac{7168}{j^4} - \frac{109395}{8j^{7/2}} - \frac{8096}{j^3} + \frac{1291491}{64j^{5/2}} + \frac{11461}{2j^2} - \frac{1464531}{128j^{3/2}} - \frac{70841}{16j} \nonumber\\
& + \frac{4517145}{1024\sqrt{j}} - \frac{1668795\sqrt{j}}{1024} + \frac{4867j}{16} \bigg) + a^2 \bigg( \frac{17384}{j^4} - \frac{39105}{2j^{7/2}} - \frac{15879}{j^3} + \frac{183455}{8j^{5/2}} + \frac{10055}{2j^2} - \frac{482973}{64j^{3/2}} - \frac{10675}{8j} \nonumber\\
& + \frac{62249}{64\sqrt{j}} \bigg) + a^4 \bigg( \frac{770}{j^4} - \frac{555}{j^{7/2}} - \frac{2109}{4j^3} + \frac{4441}{8j^{5/2}} + \frac{95}{2j^2} - \frac{615}{8j^{3/2}} \bigg) \bigg] \varepsilon^5 + \mathcal{O}(\varepsilon^{11/2})\,,
\end{align}
and the azimuthal eccentricity from Eq.~\eqref{eq:ephi_Inebvb},
\begin{align}
\label{eq:ephi2_InEj}
    e_{\varphi}^2 &= (1 - j) + \bigg( 6 - \frac{15j}{4} \bigg) \varepsilon - a \bigg( \frac{8}{\sqrt{j}} - 4\sqrt{j} \bigg) \varepsilon^{3/2} - \bigg[ \bigg( \frac{5}{2} - \frac{26}{j} + 10j \bigg) + a^2 \bigg( 2 - \frac{3}{j} \bigg) \bigg] \varepsilon^2 - a \bigg( \frac{96}{j^{3/2}} - \frac{34}{\sqrt{j}} - 20\sqrt{j} \bigg) \varepsilon^{5/2} \nonumber\\
    & - \bigg[ \bigg( \frac{87}{2} - \frac{220}{j^2} + \frac{77}{2j} + \frac{93j}{4} \bigg) + a^2 \bigg( 19 - \frac{138}{j^2} + \frac{283}{4j} \bigg) \bigg] \varepsilon^3 - a \bigg[ \bigg( \frac{1296}{j^{5/2}} - \frac{424}{j^{3/2}} - \frac{231}{\sqrt{j}} - \frac{269\sqrt{j}}{4} \bigg) + a^2 \bigg( \frac{88}{j^{5/2}} - \frac{56}{j^{3/2}}  \nonumber\\
    & - \frac{8}{\sqrt{j}} \bigg) \bigg] \varepsilon^{7/2} - \bigg[ \bigg( \frac{2737}{16} - \frac{2298}{j^3} + \frac{646}{j^2} + \frac{313}{j} + \frac{201j}{4} \bigg) + a^2 \bigg( \frac{745}{8} - \frac{12879}{4j^3} + \frac{1454}{j^2} + \frac{1833}{4j} \bigg) - a^4 \bigg( \frac{341}{16j^3} - \frac{131}{8j^2} \nonumber\\
    &  - \frac{15}{16j} \bigg) \bigg] \varepsilon^4 - a \bigg[ \bigg( \frac{18416}{j^{7/2}} - \frac{7220}{j^{5/2}} - \frac{2276}{j^{3/2}} - \frac{3759}{4\sqrt{j}} - \frac{1515\sqrt{j}}{8} \bigg) + a^2 \bigg( \frac{4276}{j^{7/2}} - \frac{2406}{j^{5/2}} - \frac{432}{j^{3/2}} - \frac{70}{\sqrt{j}} \bigg) \bigg] \varepsilon^{9/2} - \bigg[ \bigg( \frac{2033}{4}  \nonumber\\
    & - \frac{26676}{j^4} + \frac{20981}{2j^3} + \frac{5021}{2j^2} + \frac{5373}{4j} + \frac{1661j}{16} \bigg) + a^2 \bigg( \frac{1375}{4} - \frac{129735}{2j^4} + \frac{508751}{16j^3} + \frac{26127}{4j^2} + \frac{34599}{16j} \bigg) - a^4 \bigg( \frac{25517}{8j^4} \nonumber\\
    & - \frac{137285}{64j^3} - \frac{2775}{16j^2} - \frac{1731}{64j} \bigg) \bigg] \varepsilon^5 + \mathcal{O}(\varepsilon^{11/2})\,.
\end{align}
Finally, the radial frequency $\Omega_r$ ($=\omega_r$), Eq.~\eqref{eq:radialfreqn_BHP}, and $K$ ($=1+k$) are
\begin{align}
\label{eq:Omr_InEj}
    \Omega_r &= \varepsilon^{3/2}\bigg[1 - \frac{15}{8} \varepsilon + \bigg( \frac{555}{128} - \frac{15}{2\sqrt{j}} \bigg) \varepsilon^2 + \frac{12a}{j} \varepsilon^{5/2} - \bigg[ \frac{9795}{1024} - \frac{255}{8\sqrt{j}} + \frac{105}{2j^{3/2}} +  \frac{11a^2}{j^{3/2}}  \bigg] \varepsilon^3 + a \bigg[ \frac{210}{j^2} - \frac{60}{j} \nonumber\\
    & +  \frac{6a^2}{j^2} \bigg] \varepsilon^{7/2} + \bigg[ \frac{698643}{32768} - \frac{3375}{32\sqrt{j}} + \frac{225}{4j} + \frac{4725}{16j^{3/2}} - \frac{9009}{16j^{5/2}} + a^2 \bigg( \frac{141}{2j^{3/2}} - \frac{777}{2j^{5/2}} \bigg) - \frac{3a^4}{2j^{5/2}} \bigg] \varepsilon^4 + a \bigg[ \frac{3465}{j^3} - \frac{2835}{2j^2} \nonumber\\
    & - \frac{180}{j^{3/2}} + \frac{825}{4j} + a^2 \bigg( \frac{420}{j^3} - \frac{117}{2j^2} \bigg) \bigg] \varepsilon^{9/2} - \bigg[ \frac{12429153}{262144} - \frac{39825}{128\sqrt{j}} + \frac{11925}{32j} + \frac{8505}{8j^{3/2}} - \frac{1575}{2j^2} - \frac{261261}{64j^{5/2}} + \frac{109395}{16j^{7/2}} \nonumber\\
    & + a^2 \bigg( \frac{4185}{16j^{3/2}} - \frac{309}{j^2} - \frac{26565}{8j^{5/2}} + \frac{39105}{4j^{7/2}} \bigg) + a^4 \bigg( -\frac{279}{8j^{5/2}} + \frac{555}{2j^{7/2}} \bigg) \bigg] \varepsilon^5 + \mathcal{O}(\varepsilon^{11/2}) \bigg]\,, \\
\label{eq:K_InEj}
    K &= 1 + \frac{3}{j} \varepsilon - \frac{4a}{j^{3/2}} \varepsilon^{3/2} + \bigg[  \frac{105}{4j^2} - \frac{15}{4j}  +  \frac{3a^2}{2j^2} \bigg] \varepsilon^2 - a \bigg( \frac{84}{j^{5/2}} - \frac{12}{j^{3/2}} \bigg) \varepsilon^{5/2} + \bigg[ \frac{1155}{4j^3} - \frac{315}{4j^2} + \frac{15}{16j} + a^2 \bigg( \frac{105}{j^3} - \frac{33}{2j^2} \bigg) \bigg] \varepsilon^3 \nonumber\\
    & - a \bigg[ \frac{1485}{j^{7/2}} - \frac{420}{j^{5/2}} + \frac{15}{2j^{3/2}} + a^2 \bigg( \frac{60}{j^{7/2}} - \frac{12}{j^{5/2}} \bigg) \bigg] \varepsilon^{7/2} + \bigg[ \frac{225225}{64j^4} - \frac{45045}{32j^3} + \frac{4725}{64j^2} + a^2 \bigg( \frac{51975}{16j^4} - \frac{3885}{4j^3} + \frac{351}{16j^2} \bigg) \nonumber\\
    & + a^4 \bigg( \frac{105}{8j^4} - \frac{15}{4j^3} \bigg) \bigg] \varepsilon^4 - a \bigg[ \frac{25025}{j^{9/2}} - \frac{10395}{j^{7/2}} + \frac{630}{j^{5/2}} - \frac{5}{4j^{3/2}} + a^2 \bigg( \frac{3850}{j^{9/2}} - \frac{1260}{j^{7/2}} + \frac{36}{j^{5/2}} \bigg) \bigg] \varepsilon^{9/2} + \bigg[ \frac{2909907}{64j^5} \nonumber\\
    & - \frac{765765}{32j^4} + \frac{315315}{128j^3} - \frac{3465}{128j^2} + a^2 \bigg( \frac{315315}{4j^5} - \frac{273735}{8j^4} + \frac{37275}{16j^3} - \frac{285}{32j^2} \bigg) + a^4 \bigg( \frac{10395}{4j^5} - \frac{3885}{4j^4} + \frac{585}{16j^3} \bigg) \bigg] \varepsilon^5 + \mathcal{O}(\varepsilon^{11/2})\,.
\end{align}
\end{widetext}
In the Schwarzschild limit ($a=0$), $a_r$, $e_r^2$, $e_t^2$, and $e_\varphi^2$ in terms of $\varepsilon$ and $j$ agree through 5PN order with the results of Ref.~\cite{Munna:2020iju}. The comparison with PN results therefore tests the spin-dependent terms: truncated at 3PN order, these terms, together with those of $\Omega_r$ ($=\omega_r$) and $K$ ($=1+k$), agree with the aligned-spin results of Ref.~\cite{Henry:2023tka} in the test-mass limit, i.e., for a nonspinning secondary orbiting a Kerr black hole.\footnote{For the comparison, we evaluated the 3PN expressions of Ref.~\cite{Henry:2023tka} in the test-mass limit with a nonspinning secondary, identified the primary's dimensionless spin with $\tilde a$, and rewrote them in terms of $(\varepsilon,j)$ using $\varepsilon=-2E$ and $j=-2Eh^2$.} Moreover, through 4PN order, $\Omega_r$ and $K$ agree with the results of Ref.~\cite{Trestini:2026fvg} in the same limit.
%%%%%%%%%%%%%%%%%%%%%%%%%%%%%%%%%%%%%%%%%%%%%%%%%%%%%%%%%%%%%%%%
%%%%%%%%%%%%%%%%%%%%%%%%%%%%%%%%%%%%%%%%%%%%%%%%%%%%%%%%%%%%%%%%
\section{Summary and discussion}
\label{sec:concl}
We have derived the quasi-Keplerian parametrization of eccentric, equatorial geodesics of a nonspinning test mass in the Kerr spacetime in harmonic coordinates through 5PN order, exact in the eccentricity and including all spin contributions that enter at this order. We worked in the harmonic coordinates of Ruiz~\cite{Ruiz:1986}, in which the time and azimuthal coordinates coincide with their Boyer--Lindquist counterparts and, on the equatorial plane, only the radial coordinate is transformed; these coordinates have recently also been obtained to all orders in the spin from a perturbative construction~\cite{Sadu:2026wnn, Xing:2026rad}.

Starting from the Darwin parametrization in Boyer--Lindquist coordinates, we obtained the semi-major axis $a_r$ and the radial eccentricity $e_r$ from the radial coordinate relation evaluated at the turning points. The time eccentricity $e_t$ followed from the time evolution, using the relation between the relativistic and eccentric anomalies, which keeps its Keplerian form in the Schwarzschild case~\cite{Munna:2020iju} but acquires spin-dependent corrections for Kerr. The azimuthal eccentricity $e_\varphi$ and the parametrizing functions of the azimuthal equation followed from the azimuthal evolution, and, once $e_\varphi$ was known, the parametrizing functions of the Kepler equation followed from the time evolution, so that both orbit equations take the QK form. We also gave the radial frequency $\Omega_r$ and the periastron advance parameter $K$, and expressed the orbital elements and parametrizing functions in terms of the energy and angular momentum variables $\varepsilon$ and $j$. The orbital elements and parametrizing functions, in terms of both $(p,e)$ and $(\varepsilon,j)$, together with the intermediate relations $\chi(u)$ and $t_{\rm H}(u)$, are provided in the Supplemental Material~\cite{Laxman:2026QKsuppl}.

In the Schwarzschild limit $(a=0)$, our results agree with those of Ref.~\cite{Munna:2020iju} through 5PN order; for the parametrizing functions in terms of $(\varepsilon,j)$, this agreement holds by construction (see Appendix~\ref{App:A}). In the test-mass limit, the spin-dependent terms agree with the aligned-spin PN results of Ref.~\cite{Henry:2023tka} through 3PN order. Moreover, $\Omega_r$ and $K$ agree with those of Ref.~\cite{Trestini:2026fvg} through 4PN order, in both their nonspinning and spin-dependent terms. We stopped at 5PN order, the order through which the complete Schwarzschild QK parametrization, including $e_t$ and the parametrizing functions, is given in Ref.~\cite{Munna:2020iju}, which our results extend to the Kerr case. The procedure itself applies at higher orders, where, however, the expressions become longer, further harmonics may appear in the orbit equations, and the rearrangement of $t_{\rm H}(u)$ into $\sin u$ and harmonics of $\chi_{\rm s}$, and then of $V$, becomes increasingly cumbersome, as already noted in the Schwarzschild case~\cite{Munna:2020iju}. 

Our results have several applications. They provide a check of future eccentric, aligned-spin PN calculations in the test-mass limit. They allow results obtained in black hole perturbation theory in the Darwin parametrization to be expressed in terms of PN variables in harmonic coordinates. This makes them a useful input for waveform models that combine black hole perturbation theory and PN results~\cite{Laxman:2026xts, Honet:2025gge, Nagar:2022fep, Albanesi:2023bgi, vandeMeent:2023ols, Leather:2025nhu}: once written in terms of PN variables, black hole perturbation theory results can be combined with PN results that include the dependence on the mass ratio, so that this dependence is modeled analytically through the PN order at which it is known, which remains challenging for waveforms based entirely on self-force calculations. A natural extension is to include the spin of the secondary and, more generally, effects beyond the test-mass limit considered here.
%%%%%%%%%%%%%%%%%%%%%%%%%%%%%%%%%%%%%%%%%
%%%%%%%%%%%%%%%%%%%%%%%%%%%%%%%%%%%%%%%%%
\acknowledgments
M.L. thanks Chandra Kant Mishra and Ryuichi Fujita for suggesting this project and for their constant encouragement, and the members of the Gravitation and Cosmology group at the Department of Physics, Indian Institute of Technology (IIT) Madras, for useful discussions. M.L. also thanks David Trestini and Adam Pound for useful discussions during the $29^{\rm th}$ Capra Meeting, and is especially grateful to David Trestini for critical comments on an earlier version of this work, which prompted the author to reexamine the choice of coordinates. 

\noindent\textit{AI Usage Declaration}: The author used Claude (Anthropic), ChatGPT (OpenAI), and Gemini (Google) for assistance with the literature survey, for cross-checking the expressions in the paper against those in the Supplemental Material, and for language editing and checking the consistency of the text. All derivations and results were obtained by the author, who verified all AI-assisted checks and changes and takes full responsibility for the content.
%%%%%%%%%%%%%%%%%%%%%%%%%%%%%%%%%%%%%%%%%%%%%%%%%%%
%%%%%%%%%%%%%%%%%%%%%%%%%%%%%%%%%%%%%%%%%%%%%%%%%%%
\appendix
\section{Parametrizing functions of the Kepler and azimuthal equations}
\label{App:A}
In this appendix we give the parametrizing functions of the Kepler equation, Eq.~\eqref{eq:ell_QKfinal}, and of the azimuthal equation, Eq.~\eqref{eq:phiHByK_finalStructure}, in terms of $\varepsilon$ and $j$. Those of the Kepler equation are
\begin{widetext}
\begin{align}
    f_{t} &= -\sqrt{1-j}\,\bigg\{ \frac{2a}{j}\, \varepsilon^{5/2} - \frac{2(5+a^2)}{j^{3/2}}\, \varepsilon^3 + a \bigg[ \frac{1}{1-j} \bigg( 4 - \frac{195}{4j} + \frac{47}{j^2} \bigg) + \frac{a^2}{j^2} \bigg] \varepsilon^{7/2} \nonumber\\
    & - \bigg[ \frac{5}{1-j} \bigg( \frac{101}{4j^{5/2}} - \frac{28}{j^{3/2}} + \frac{5}{\sqrt{j}} \bigg) + \frac{5a^2}{1-j} \bigg( \frac{20}{j^{5/2}} - \frac{79}{4j^{3/2}} + \frac{1}{\sqrt{j}} \bigg) + \frac{3a^4}{8j^{5/2}} \bigg] \varepsilon^4 - \frac{a}{1-j} \bigg[ \frac{1}{1-j} \bigg( \frac{2577}{16} - \frac{3477}{4j^3} + \frac{14463}{8j^2}  \nonumber\\
    & + \frac{15}{j^{3/2}} - \frac{69715}{64j} - \frac{30}{\sqrt{j}} + 15\sqrt{j} - \frac{73j}{8} \bigg) - a^2 \bigg( \frac{471}{4j^3} - \frac{923}{8j^2} + \frac{15}{4j} \bigg) \bigg] \varepsilon^{9/2} + \frac{1}{1-j} \bigg[ \frac{1}{1-j} \bigg( 75 - \frac{13307}{8j^{7/2}} + \frac{116095}{32j^{5/2}} + \frac{75}{j^2} \nonumber\\
    & - \frac{157077}{64j^{3/2}} - \frac{150}{j} + \frac{8827}{16\sqrt{j}} - \frac{445\sqrt{j}}{8} \bigg) + \frac{a^2}{1-j} \bigg( 39 - \frac{11045}{4j^{7/2}} + \frac{22797}{4j^{5/2}} + \frac{39}{j^2} - \frac{213827}{64j^{3/2}} - \frac{78}{j} + \frac{6719}{16\sqrt{j}} - \frac{89\sqrt{j}}{8} \bigg) \nonumber\\
    & - a^4 \bigg( \frac{343}{4j^{7/2}} - \frac{5449}{64j^{5/2}} + \frac{45}{16j^{3/2}} \bigg) \bigg] \varepsilon^5 \bigg\} + \mathcal{O}(\varepsilon^{11/2})\,, \\
    g_{t} &= \frac{15}{2\sqrt{j}}\, \varepsilon^2 - \frac{12a}{j}\, \varepsilon^{5/2} + \bigg[ \frac{15}{16} \bigg( \frac{56}{j^{3/2}} - \frac{19}{\sqrt{j}} \bigg) + \frac{11a^2}{j^{3/2}} \bigg] \varepsilon^3 - a \bigg[ \frac{15}{2} \bigg( \frac{28}{j^2} - \frac{5}{j} \bigg) + \frac{6a^2}{j^2} \bigg] \varepsilon^{7/2} \nonumber\\
    & + \bigg[ 9 \bigg( \frac{1001}{16j^{5/2}} - \frac{175}{8j^{3/2}} - \frac{25}{4j} + \frac{1125}{256\sqrt{j}} \bigg) + \frac{21a^2}{8} \bigg( \frac{148}{j^{5/2}} - \frac{19}{j^{3/2}} \bigg) + \frac{3a^4}{2j^{5/2}} \bigg] \varepsilon^4 - a \bigg[ 15 \bigg( \frac{231}{j^3} - \frac{273}{4j^2} - \frac{12}{j^{3/2}} + \frac{179}{32j} \bigg) \nonumber\\
    & + \frac{21a^2}{4} \bigg( \frac{80}{j^3} - \frac{9}{j^2} \bigg) \bigg] \varepsilon^{9/2} + \bigg[ 9 \bigg( \frac{12155}{16j^{7/2}} - \frac{43043}{128j^{5/2}} - \frac{175}{2j^2} + \frac{13265}{256j^{3/2}} + \frac{475}{16j} - \frac{20025}{2048\sqrt{j}} \bigg) \nonumber\\
    & + a^2 \bigg( \frac{39105}{4j^{7/2}} - \frac{41475}{16j^{5/2}} - \frac{309}{j^2} + \frac{15405}{128j^{3/2}} \bigg) + a^4 \bigg( \frac{555}{2j^{7/2}} - \frac{513}{16j^{5/2}} \bigg) \bigg] \varepsilon^5 + \mathcal{O}(\varepsilon^{11/2})\,,  \\
    i_{t} &= -\frac{a}{2} \bigg( \frac{1}{j^2} - \frac{1}{j} \bigg) \varepsilon^{7/2} + \bigg[ \frac{95}{32} \bigg( \frac{1}{j^{5/2}} - \frac{1}{j^{3/2}} \bigg) + \frac{15a^2}{8} \bigg( \frac{1}{j^{5/2}} - \frac{1}{j^{3/2}} \bigg) \bigg] \varepsilon^4 - a \bigg[ \frac{1}{16} \bigg( \frac{288}{j^3} - \frac{287}{j^2} + \frac{17}{j} \bigg)  \nonumber\\
    & + 3a^2 \bigg( \frac{1}{j^3} - \frac{1}{j^2} \bigg) \bigg] \varepsilon^{9/2} + \bigg[ \bigg( \frac{1669}{32j^{7/2}} - \frac{13637}{256j^{5/2}} + \frac{1995}{256j^{3/2}} \bigg) + a^2 \bigg( \frac{71}{j^{7/2}} - \frac{4461}{64j^{5/2}} + \frac{315}{64j^{3/2}} \bigg) \nonumber \\
    & + 3a^4 \bigg( \frac{1}{j^{7/2}} - \frac{1}{j^{5/2}} \bigg) \bigg] \varepsilon^5 + \mathcal{O}(\varepsilon^{11/2})\,, \\
    h_{t} &= -\sqrt{1-j}\,\bigg\{ a \bigg[ \frac{1}{4} \bigg( \frac{1}{j^3} - \frac{1}{j^2} \bigg) + \frac{a^2}{12} \bigg( \frac{1}{j^3} - \frac{1}{j^2} \bigg) \bigg] \varepsilon^{9/2} - \bigg[ \frac{9}{8} \bigg( \frac{1}{j^{7/2}} - \frac{1}{j^{5/2}} \bigg) + \frac{5a^2}{4} \bigg( \frac{1}{j^{7/2}} - \frac{1}{j^{5/2}} \bigg) \nonumber \\
    & + \frac{a^4}{8} \bigg( \frac{1}{j^{7/2}} - \frac{1}{j^{5/2}} \bigg) \bigg] \varepsilon^5 \bigg\} + \mathcal{O}(\varepsilon^{11/2})\,,
\end{align}
\end{widetext}
and those of the azimuthal equation are
\begin{widetext}
\begin{align}
    f_{\varphi} &= \frac{1}{8} \bigg( \frac{1}{j^2} - \frac{1}{j} \bigg) \varepsilon^2 + \bigg[ \bigg( \frac{5}{2j^3} - \frac{9}{4j^2} + \frac{1}{32j} \bigg) + \frac{3a^2}{4} \bigg( \frac{1}{j^3} - \frac{1}{j^2} \bigg) \bigg] \varepsilon^3 - a \bigg[ \bigg( \frac{10}{j^{7/2}} - \frac{19}{2j^{5/2}} \bigg) + a^2 \bigg( \frac{1}{j^{7/2}} - \frac{1}{j^{5/2}} \bigg) \bigg] \varepsilon^{7/2} \nonumber\\
    & + \bigg[ \bigg( \frac{669}{16j^4} - \frac{309}{8j^3} + \frac{3}{j^2} \bigg) + a^2 \bigg( \frac{149}{4j^4} - \frac{73}{2j^3} + \frac{17}{16j^2} \bigg) + \frac{a^4}{2} \bigg( \frac{1}{j^4} - \frac{1}{j^3} \bigg) \bigg] \varepsilon^4 - a \bigg[ \bigg( \frac{292}{j^{9/2}} - \frac{278}{j^{7/2}} + \frac{165}{8j^{5/2}} \bigg) \nonumber\\
    & + a^2 \bigg( \frac{76}{j^{9/2}} - \frac{74}{j^{7/2}} + \frac{13}{4j^{5/2}} \bigg) \bigg] \varepsilon^{9/2} + \bigg[ \bigg( \frac{1329}{2j^5} - \frac{2631}{4j^4} + \frac{3117}{32j^3} - \frac{39}{32j^2} \bigg) + a^2 \bigg( \frac{4875}{4j^5} - \frac{1201}{j^4} + \frac{907}{8j^3} - \frac{7}{16j^2} \bigg) \nonumber\\
    & + a^4 \bigg( \frac{159}{2j^5} - \frac{315}{4j^4} + \frac{41}{8j^3} \bigg) \bigg] \varepsilon^5 + \mathcal{O}(\varepsilon^{11/2})\,, \\
    g_{\varphi} &= a\sqrt{1-j}\,\bigg\{ a\bigg[ \frac{3}{8} \bigg( \frac{1}{j^4} - \frac{1}{j^3} \bigg) + \frac{a^2}{32} \bigg( \frac{1}{j^4} - \frac{1}{j^3} \bigg) \bigg] \varepsilon^4 - \bigg[ \frac{8}{3} \bigg( \frac{1}{j^{9/2}} - \frac{1}{j^{7/2}} \bigg) + 2a^2 \bigg( \frac{1}{j^{9/2}} - \frac{1}{j^{7/2}} \bigg) \bigg] \varepsilon^{9/2} \nonumber\\
    & + a\bigg[ \bigg( \frac{25}{j^5} - \frac{193}{8j^4} + \frac{25}{64j^3} \bigg) + a^2 \bigg( \frac{15}{4j^5} - \frac{119}{32j^4} + \frac{19}{256j^3} \bigg) \bigg] \varepsilon^5 \bigg\} + \mathcal{O}(\varepsilon^{11/2})\,, \\
    i_{\varphi} &= \bigg[ \frac{3}{256} \bigg( \frac{1}{j^4} - \frac{2}{j^3} + \frac{1}{j^2} \bigg) - \frac{a^2}{64} \bigg( \frac{1}{j^4} - \frac{2}{j^3} + \frac{1}{j^2} \bigg) \bigg] \varepsilon^4 + \bigg[ \frac{3}{512} \bigg( \frac{80}{j^5} - \frac{152}{j^4} + \frac{73}{j^3} - \frac{1}{j^2} \bigg) \nonumber\\
    & + \frac{a^2}{128} \bigg( \frac{2}{j^5} - \frac{12}{j^4} + \frac{9}{j^3} + \frac{1}{j^2} \bigg) + \frac{3a^4}{32} \bigg( \frac{1}{j^5} - \frac{2}{j^4} + \frac{1}{j^3} \bigg) \bigg] \varepsilon^5 + \mathcal{O}(\varepsilon^{11/2})\,.
\end{align}
\end{widetext}
In the Schwarzschild limit ($a=0$), Eqs.~\eqref{eq:phiHByK_coeffn}, \eqref{eq:ell_QKfinal_coeff}, and~\eqref{eq:pande_InEandJ} reduce to the results of Ref.~\cite{Munna:2020iju}. Since the above functions are obtained by substituting Eq.~\eqref{eq:pande_InEandJ} into Eqs.~\eqref{eq:phiHByK_coeffn} and~\eqref{eq:ell_QKfinal_coeff}, their spin-independent terms are, by construction, consistent with Ref.~\cite{Munna:2020iju} through 5PN order. Truncated at 3PN order, the spin-dependent terms agree with the aligned-spin results of Ref.~\cite{Henry:2023tka} in the test-mass limit, with the comparison carried out as described in Sec.~\ref{sec:final_results}.
%%%%%%%%%%%%%%%%%%%%%%%%%%%%%%
%%%%%%%%%%%%%%%%%%%%%%%%%%%%
\bibliographystyle{apsrev4-1}
\bibliography{master}

\begin{thebibliography}{84}%
\makeatletter
\providecommand \@ifxundefined [1]{%
 \@ifx{#1\undefined}
}%
\providecommand \@ifnum [1]{%
 \ifnum #1\expandafter \@firstoftwo
 \else \expandafter \@secondoftwo
 \fi
}%
\providecommand \@ifx [1]{%
 \ifx #1\expandafter \@firstoftwo
 \else \expandafter \@secondoftwo
 \fi
}%
\providecommand \natexlab [1]{#1}%
\providecommand \enquote  [1]{``#1''}%
\providecommand \bibnamefont  [1]{#1}%
\providecommand \bibfnamefont [1]{#1}%
\providecommand \citenamefont [1]{#1}%
\providecommand \href@noop [0]{\@secondoftwo}%
\providecommand \href [0]{\begingroup \@sanitize@url \@href}%
\providecommand \@href[1]{\@@startlink{#1}\@@href}%
\providecommand \@@href[1]{\endgroup#1\@@endlink}%
\providecommand \@sanitize@url [0]{\catcode `\\12\catcode `\$12\catcode
  `\&12\catcode `\#12\catcode `\^12\catcode `\_12\catcode `\%12\relax}%
\providecommand \@@startlink[1]{}%
\providecommand \@@endlink[0]{}%
\providecommand \url  [0]{\begingroup\@sanitize@url \@url }%
\providecommand \@url [1]{\endgroup\@href {#1}{\urlprefix }}%
\providecommand \urlprefix  [0]{URL }%
\providecommand \Eprint [0]{\href }%
\providecommand \doibase [0]{http://dx.doi.org/}%
\providecommand \selectlanguage [0]{\@gobble}%
\providecommand \bibinfo  [0]{\@secondoftwo}%
\providecommand \bibfield  [0]{\@secondoftwo}%
\providecommand \translation [1]{[#1]}%
\providecommand \BibitemOpen [0]{}%
\providecommand \bibitemStop [0]{}%
\providecommand \bibitemNoStop [0]{.\EOS\space}%
\providecommand \EOS [0]{\spacefactor3000\relax}%
\providecommand \BibitemShut  [1]{\csname bibitem#1\endcsname}%
\let\auto@bib@innerbib\@empty
%</preamble>
\bibitem [{\citenamefont {Amaro-Seoane}\ \emph {et~al.}(2017)\citenamefont
  {Amaro-Seoane} \emph {et~al.}}]{LISA:2017pwj}%
  \BibitemOpen
  \bibfield  {author} {\bibinfo {author} {\bibfnamefont {P.}~\bibnamefont
  {Amaro-Seoane}} \emph {et~al.} (\bibinfo {collaboration} {LISA}),\
  }\href@noop {} {\  (\bibinfo {year} {2017})},\ \Eprint
  {http://arxiv.org/abs/1702.00786} {arXiv:1702.00786 [astro-ph.IM]}
  \BibitemShut {NoStop}%
\bibitem [{\citenamefont {Colpi}\ \emph {et~al.}(2024)\citenamefont {Colpi}
  \emph {et~al.}}]{Colpi:2024xhw}%
  \BibitemOpen
  \bibfield  {author} {\bibinfo {author} {\bibfnamefont {M.}~\bibnamefont
  {Colpi}} \emph {et~al.} (\bibinfo {collaboration} {LISA}),\ }\href@noop {} {\
   (\bibinfo {year} {2024})},\ \Eprint {http://arxiv.org/abs/2402.07571}
  {arXiv:2402.07571 [astro-ph.CO]} \BibitemShut {NoStop}%
\bibitem [{\citenamefont {Babak}\ \emph {et~al.}(2017)\citenamefont {Babak},
  \citenamefont {Gair}, \citenamefont {Sesana}, \citenamefont {Barausse},
  \citenamefont {Sopuerta}, \citenamefont {Berry}, \citenamefont {Berti},
  \citenamefont {Amaro-Seoane}, \citenamefont {Petiteau},\ and\ \citenamefont
  {Klein}}]{Babak:2017tow}%
  \BibitemOpen
  \bibfield  {author} {\bibinfo {author} {\bibfnamefont {S.}~\bibnamefont
  {Babak}}, \bibinfo {author} {\bibfnamefont {J.}~\bibnamefont {Gair}},
  \bibinfo {author} {\bibfnamefont {A.}~\bibnamefont {Sesana}}, \bibinfo
  {author} {\bibfnamefont {E.}~\bibnamefont {Barausse}}, \bibinfo {author}
  {\bibfnamefont {C.~F.}\ \bibnamefont {Sopuerta}}, \bibinfo {author}
  {\bibfnamefont {C.~P.~L.}\ \bibnamefont {Berry}}, \bibinfo {author}
  {\bibfnamefont {E.}~\bibnamefont {Berti}}, \bibinfo {author} {\bibfnamefont
  {P.}~\bibnamefont {Amaro-Seoane}}, \bibinfo {author} {\bibfnamefont
  {A.}~\bibnamefont {Petiteau}}, \ and\ \bibinfo {author} {\bibfnamefont
  {A.}~\bibnamefont {Klein}},\ }\href {\doibase 10.1103/PhysRevD.95.103012}
  {\bibfield  {journal} {\bibinfo  {journal} {Phys. Rev. D}\ }\textbf {\bibinfo
  {volume} {95}},\ \bibinfo {pages} {103012} (\bibinfo {year} {2017})},\
  \Eprint {http://arxiv.org/abs/1703.09722} {arXiv:1703.09722 [gr-qc]}
  \BibitemShut {NoStop}%
\bibitem [{\citenamefont {Luo}\ \emph {et~al.}(2016)\citenamefont {Luo} \emph
  {et~al.}}]{TianQin:2015yph}%
  \BibitemOpen
  \bibfield  {author} {\bibinfo {author} {\bibfnamefont {J.}~\bibnamefont
  {Luo}} \emph {et~al.} (\bibinfo {collaboration} {TianQin}),\ }\href {\doibase
  10.1088/0264-9381/33/3/035010} {\bibfield  {journal} {\bibinfo  {journal}
  {Class. Quant. Grav.}\ }\textbf {\bibinfo {volume} {33}},\ \bibinfo {pages}
  {035010} (\bibinfo {year} {2016})},\ \Eprint
  {http://arxiv.org/abs/1512.02076} {arXiv:1512.02076 [astro-ph.IM]}
  \BibitemShut {NoStop}%
\bibitem [{\citenamefont {Hu}\ and\ \citenamefont {Wu}(2017)}]{Hu:2017mde}%
  \BibitemOpen
  \bibfield  {author} {\bibinfo {author} {\bibfnamefont {W.-R.}\ \bibnamefont
  {Hu}}\ and\ \bibinfo {author} {\bibfnamefont {Y.-L.}\ \bibnamefont {Wu}},\
  }\href {\doibase 10.1093/nsr/nwx116} {\bibfield  {journal} {\bibinfo
  {journal} {Natl. Sci. Rev.}\ }\textbf {\bibinfo {volume} {4}},\ \bibinfo
  {pages} {685} (\bibinfo {year} {2017})}\BibitemShut {NoStop}%
\bibitem [{\citenamefont {Mandel}\ and\ \citenamefont
  {Gair}(2009)}]{Mandel:2008bc}%
  \BibitemOpen
  \bibfield  {author} {\bibinfo {author} {\bibfnamefont {I.}~\bibnamefont
  {Mandel}}\ and\ \bibinfo {author} {\bibfnamefont {J.~R.}\ \bibnamefont
  {Gair}},\ }\href {\doibase 10.1088/0264-9381/26/9/094036} {\bibfield
  {journal} {\bibinfo  {journal} {Class. Quant. Grav.}\ }\textbf {\bibinfo
  {volume} {26}},\ \bibinfo {pages} {094036} (\bibinfo {year} {2009})},\
  \Eprint {http://arxiv.org/abs/0811.0138} {arXiv:0811.0138 [gr-qc]}
  \BibitemShut {NoStop}%
\bibitem [{\citenamefont {Amaro-Seoane}(2018)}]{Amaro-Seoane:2018gbb}%
  \BibitemOpen
  \bibfield  {author} {\bibinfo {author} {\bibfnamefont {P.}~\bibnamefont
  {Amaro-Seoane}},\ }\href {\doibase 10.1103/PhysRevD.98.063018} {\bibfield
  {journal} {\bibinfo  {journal} {Phys. Rev. D}\ }\textbf {\bibinfo {volume}
  {98}},\ \bibinfo {pages} {063018} (\bibinfo {year} {2018})},\ \Eprint
  {http://arxiv.org/abs/1807.03824} {arXiv:1807.03824 [astro-ph.HE]}
  \BibitemShut {NoStop}%
\bibitem [{\citenamefont {Kawamura}\ \emph {et~al.}(2021)\citenamefont
  {Kawamura} \emph {et~al.}}]{Kawamura:2020pcg}%
  \BibitemOpen
  \bibfield  {author} {\bibinfo {author} {\bibfnamefont {S.}~\bibnamefont
  {Kawamura}} \emph {et~al.},\ }\href {\doibase 10.1093/ptep/ptab019}
  {\bibfield  {journal} {\bibinfo  {journal} {PTEP}\ }\textbf {\bibinfo
  {volume} {2021}},\ \bibinfo {pages} {05A105} (\bibinfo {year} {2021})},\
  \Eprint {http://arxiv.org/abs/2006.13545} {arXiv:2006.13545 [gr-qc]}
  \BibitemShut {NoStop}%
\bibitem [{\citenamefont {Giri}\ \emph {et~al.}(2026)\citenamefont {Giri},
  \citenamefont {Mukherjee}, \citenamefont {Ganguly},\ and\ \citenamefont
  {Mitra}}]{Giri:2026imri}%
  \BibitemOpen
  \bibfield  {author} {\bibinfo {author} {\bibfnamefont {D.}~\bibnamefont
  {Giri}}, \bibinfo {author} {\bibfnamefont {S.}~\bibnamefont {Mukherjee}},
  \bibinfo {author} {\bibfnamefont {A.}~\bibnamefont {Ganguly}}, \ and\
  \bibinfo {author} {\bibfnamefont {S.}~\bibnamefont {Mitra}},\ }\href@noop {}
  {\  (\bibinfo {year} {2026})},\ \Eprint {http://arxiv.org/abs/2611.21323}
  {arXiv:2611.21323 [gr-qc]} \BibitemShut {NoStop}%
\bibitem [{\citenamefont {Amaro-Seoane}\ \emph {et~al.}(2007)\citenamefont
  {Amaro-Seoane}, \citenamefont {Gair}, \citenamefont {Freitag}, \citenamefont
  {Coleman~Miller}, \citenamefont {Mandel}, \citenamefont {Cutler},\ and\
  \citenamefont {Babak}}]{Amaro-Seoane:2007osp}%
  \BibitemOpen
  \bibfield  {author} {\bibinfo {author} {\bibfnamefont {P.}~\bibnamefont
  {Amaro-Seoane}}, \bibinfo {author} {\bibfnamefont {J.~R.}\ \bibnamefont
  {Gair}}, \bibinfo {author} {\bibfnamefont {M.}~\bibnamefont {Freitag}},
  \bibinfo {author} {\bibfnamefont {M.}~\bibnamefont {Coleman~Miller}},
  \bibinfo {author} {\bibfnamefont {I.}~\bibnamefont {Mandel}}, \bibinfo
  {author} {\bibfnamefont {C.~J.}\ \bibnamefont {Cutler}}, \ and\ \bibinfo
  {author} {\bibfnamefont {S.}~\bibnamefont {Babak}},\ }\href {\doibase
  10.1088/0264-9381/24/17/R01} {\bibfield  {journal} {\bibinfo  {journal}
  {Class. Quant. Grav.}\ }\textbf {\bibinfo {volume} {24}},\ \bibinfo {pages}
  {R113} (\bibinfo {year} {2007})},\ \Eprint
  {http://arxiv.org/abs/astro-ph/0703495} {arXiv:astro-ph/0703495} \BibitemShut
  {NoStop}%
\bibitem [{\citenamefont {Hong}\ and\ \citenamefont
  {Lee}(2015)}]{Hong:2015aba}%
  \BibitemOpen
  \bibfield  {author} {\bibinfo {author} {\bibfnamefont {J.}~\bibnamefont
  {Hong}}\ and\ \bibinfo {author} {\bibfnamefont {H.~M.}\ \bibnamefont {Lee}},\
  }\href {\doibase 10.1093/mnras/stv035} {\bibfield  {journal} {\bibinfo
  {journal} {Mon. Not. Roy. Astron. Soc.}\ }\textbf {\bibinfo {volume} {448}},\
  \bibinfo {pages} {754} (\bibinfo {year} {2015})},\ \Eprint
  {http://arxiv.org/abs/1501.02717} {arXiv:1501.02717 [astro-ph.GA]}
  \BibitemShut {NoStop}%
\bibitem [{\citenamefont {Haster}\ \emph {et~al.}(2016)\citenamefont {Haster},
  \citenamefont {Antonini}, \citenamefont {Kalogera},\ and\ \citenamefont
  {Mandel}}]{Haster:2016ewz}%
  \BibitemOpen
  \bibfield  {author} {\bibinfo {author} {\bibfnamefont {C.-J.}\ \bibnamefont
  {Haster}}, \bibinfo {author} {\bibfnamefont {F.}~\bibnamefont {Antonini}},
  \bibinfo {author} {\bibfnamefont {V.}~\bibnamefont {Kalogera}}, \ and\
  \bibinfo {author} {\bibfnamefont {I.}~\bibnamefont {Mandel}},\ }\href
  {\doibase 10.3847/0004-637X/832/2/192} {\bibfield  {journal} {\bibinfo
  {journal} {Astrophys. J.}\ }\textbf {\bibinfo {volume} {832}},\ \bibinfo
  {pages} {192} (\bibinfo {year} {2016})},\ \Eprint
  {http://arxiv.org/abs/1606.07097} {arXiv:1606.07097 [astro-ph.HE]}
  \BibitemShut {NoStop}%
\bibitem [{\citenamefont {Leigh}\ \emph {et~al.}(2014)\citenamefont {Leigh},
  \citenamefont {L\"utzgendorf}, \citenamefont {Geller}, \citenamefont
  {Maccarone}, \citenamefont {Heinke},\ and\ \citenamefont
  {Sesana}}]{Leigh:2014oda}%
  \BibitemOpen
  \bibfield  {author} {\bibinfo {author} {\bibfnamefont {N.~W.~C.}\
  \bibnamefont {Leigh}}, \bibinfo {author} {\bibfnamefont {N.}~\bibnamefont
  {L\"utzgendorf}}, \bibinfo {author} {\bibfnamefont {A.~M.}\ \bibnamefont
  {Geller}}, \bibinfo {author} {\bibfnamefont {T.~J.}\ \bibnamefont
  {Maccarone}}, \bibinfo {author} {\bibfnamefont {C.}~\bibnamefont {Heinke}}, \
  and\ \bibinfo {author} {\bibfnamefont {A.}~\bibnamefont {Sesana}},\ }\href
  {\doibase 10.1093/mnras/stu1437} {\bibfield  {journal} {\bibinfo  {journal}
  {Mon. Not. Roy. Astron. Soc.}\ }\textbf {\bibinfo {volume} {444}},\ \bibinfo
  {pages} {29} (\bibinfo {year} {2014})},\ \Eprint
  {http://arxiv.org/abs/1407.4459} {arXiv:1407.4459 [astro-ph.SR]} \BibitemShut
  {NoStop}%
\bibitem [{\citenamefont {Antonini}\ and\ \citenamefont
  {Gieles}(2020)}]{Antonini:2019ulv}%
  \BibitemOpen
  \bibfield  {author} {\bibinfo {author} {\bibfnamefont {F.}~\bibnamefont
  {Antonini}}\ and\ \bibinfo {author} {\bibfnamefont {M.}~\bibnamefont
  {Gieles}},\ }\href {\doibase 10.1093/mnras/stz3584} {\bibfield  {journal}
  {\bibinfo  {journal} {Mon. Not. Roy. Astron. Soc.}\ }\textbf {\bibinfo
  {volume} {492}},\ \bibinfo {pages} {2936} (\bibinfo {year} {2020})},\ \Eprint
  {http://arxiv.org/abs/1906.11855} {arXiv:1906.11855 [astro-ph.HE]}
  \BibitemShut {NoStop}%
\bibitem [{\citenamefont {Gond\'an}\ and\ \citenamefont
  {Kocsis}(2021)}]{Gondan:2020svr}%
  \BibitemOpen
  \bibfield  {author} {\bibinfo {author} {\bibfnamefont {L.}~\bibnamefont
  {Gond\'an}}\ and\ \bibinfo {author} {\bibfnamefont {B.}~\bibnamefont
  {Kocsis}},\ }\href {\doibase 10.1093/mnras/stab1722} {\bibfield  {journal}
  {\bibinfo  {journal} {Mon. Not. Roy. Astron. Soc.}\ }\textbf {\bibinfo
  {volume} {506}},\ \bibinfo {pages} {1665} (\bibinfo {year} {2021})},\ \Eprint
  {http://arxiv.org/abs/2011.02507} {arXiv:2011.02507 [astro-ph.HE]}
  \BibitemShut {NoStop}%
\bibitem [{\citenamefont {Reynolds}(2021)}]{Reynolds:2020jwt}%
  \BibitemOpen
  \bibfield  {author} {\bibinfo {author} {\bibfnamefont {C.~S.}\ \bibnamefont
  {Reynolds}},\ }\href {\doibase 10.1146/annurev-astro-112420-035022}
  {\bibfield  {journal} {\bibinfo  {journal} {Ann. Rev. Astron. Astrophys.}\
  }\textbf {\bibinfo {volume} {59}},\ \bibinfo {pages} {117} (\bibinfo {year}
  {2021})},\ \Eprint {http://arxiv.org/abs/2011.08948} {arXiv:2011.08948
  [astro-ph.HE]} \BibitemShut {NoStop}%
\bibitem [{\citenamefont {Ramos-Buades}\ \emph {et~al.}(2020)\citenamefont
  {Ramos-Buades}, \citenamefont {Tiwari}, \citenamefont {Haney},\ and\
  \citenamefont {Husa}}]{Ramos-Buades:2020eju}%
  \BibitemOpen
  \bibfield  {author} {\bibinfo {author} {\bibfnamefont {A.}~\bibnamefont
  {Ramos-Buades}}, \bibinfo {author} {\bibfnamefont {S.}~\bibnamefont
  {Tiwari}}, \bibinfo {author} {\bibfnamefont {M.}~\bibnamefont {Haney}}, \
  and\ \bibinfo {author} {\bibfnamefont {S.}~\bibnamefont {Husa}},\ }\href
  {\doibase 10.1103/PhysRevD.102.043005} {\bibfield  {journal} {\bibinfo
  {journal} {Phys. Rev. D}\ }\textbf {\bibinfo {volume} {102}},\ \bibinfo
  {pages} {043005} (\bibinfo {year} {2020})},\ \Eprint
  {http://arxiv.org/abs/2005.14016} {arXiv:2005.14016 [gr-qc]} \BibitemShut
  {NoStop}%
\bibitem [{\citenamefont {Favata}\ \emph {et~al.}(2022)\citenamefont {Favata},
  \citenamefont {Kim}, \citenamefont {Arun}, \citenamefont {Kim},\ and\
  \citenamefont {Lee}}]{Favata:2021vhw}%
  \BibitemOpen
  \bibfield  {author} {\bibinfo {author} {\bibfnamefont {M.}~\bibnamefont
  {Favata}}, \bibinfo {author} {\bibfnamefont {C.}~\bibnamefont {Kim}},
  \bibinfo {author} {\bibfnamefont {K.~G.}\ \bibnamefont {Arun}}, \bibinfo
  {author} {\bibfnamefont {J.}~\bibnamefont {Kim}}, \ and\ \bibinfo {author}
  {\bibfnamefont {H.~W.}\ \bibnamefont {Lee}},\ }\href {\doibase
  10.1103/PhysRevD.105.023003} {\bibfield  {journal} {\bibinfo  {journal}
  {Phys. Rev. D}\ }\textbf {\bibinfo {volume} {105}},\ \bibinfo {pages}
  {023003} (\bibinfo {year} {2022})},\ \Eprint
  {http://arxiv.org/abs/2108.05861} {arXiv:2108.05861 [gr-qc]} \BibitemShut
  {NoStop}%
\bibitem [{\citenamefont {Bhat}\ \emph {et~al.}(2023)\citenamefont {Bhat},
  \citenamefont {Saini}, \citenamefont {Favata},\ and\ \citenamefont
  {Arun}}]{Bhat:2022amc}%
  \BibitemOpen
  \bibfield  {author} {\bibinfo {author} {\bibfnamefont {S.~A.}\ \bibnamefont
  {Bhat}}, \bibinfo {author} {\bibfnamefont {P.}~\bibnamefont {Saini}},
  \bibinfo {author} {\bibfnamefont {M.}~\bibnamefont {Favata}}, \ and\ \bibinfo
  {author} {\bibfnamefont {K.~G.}\ \bibnamefont {Arun}},\ }\href {\doibase
  10.1103/PhysRevD.107.024009} {\bibfield  {journal} {\bibinfo  {journal}
  {Phys. Rev. D}\ }\textbf {\bibinfo {volume} {107}},\ \bibinfo {pages}
  {024009} (\bibinfo {year} {2023})},\ \Eprint
  {http://arxiv.org/abs/2207.13761} {arXiv:2207.13761 [gr-qc]} \BibitemShut
  {NoStop}%
\bibitem [{\citenamefont {Divyajyoti}\ \emph {et~al.}(2024)\citenamefont
  {Divyajyoti}, \citenamefont {Kumar}, \citenamefont {Tibrewal}, \citenamefont
  {Romero-Shaw},\ and\ \citenamefont {Mishra}}]{Divyajyoti:2023rht}%
  \BibitemOpen
  \bibfield  {author} {\bibinfo {author} {\bibnamefont {Divyajyoti}}, \bibinfo
  {author} {\bibfnamefont {S.}~\bibnamefont {Kumar}}, \bibinfo {author}
  {\bibfnamefont {S.}~\bibnamefont {Tibrewal}}, \bibinfo {author}
  {\bibfnamefont {I.~M.}\ \bibnamefont {Romero-Shaw}}, \ and\ \bibinfo {author}
  {\bibfnamefont {C.~K.}\ \bibnamefont {Mishra}},\ }\href {\doibase
  10.1103/PhysRevD.109.043037} {\bibfield  {journal} {\bibinfo  {journal}
  {Phys. Rev. D}\ }\textbf {\bibinfo {volume} {109}},\ \bibinfo {pages}
  {043037} (\bibinfo {year} {2024})},\ \Eprint
  {http://arxiv.org/abs/2309.16638} {arXiv:2309.16638 [gr-qc]} \BibitemShut
  {NoStop}%
\bibitem [{\citenamefont {Nagar}\ and\ \citenamefont
  {Albanesi}(2022)}]{Nagar:2022fep}%
  \BibitemOpen
  \bibfield  {author} {\bibinfo {author} {\bibfnamefont {A.}~\bibnamefont
  {Nagar}}\ and\ \bibinfo {author} {\bibfnamefont {S.}~\bibnamefont
  {Albanesi}},\ }\href {\doibase 10.1103/PhysRevD.106.064049} {\bibfield
  {journal} {\bibinfo  {journal} {Phys. Rev. D}\ }\textbf {\bibinfo {volume}
  {106}},\ \bibinfo {pages} {064049} (\bibinfo {year} {2022})},\ \Eprint
  {http://arxiv.org/abs/2207.14002} {arXiv:2207.14002 [gr-qc]} \BibitemShut
  {NoStop}%
\bibitem [{\citenamefont {Albanesi}\ \emph {et~al.}(2023)\citenamefont
  {Albanesi}, \citenamefont {Bernuzzi}, \citenamefont {Damour}, \citenamefont
  {Nagar},\ and\ \citenamefont {Placidi}}]{Albanesi:2023bgi}%
  \BibitemOpen
  \bibfield  {author} {\bibinfo {author} {\bibfnamefont {S.}~\bibnamefont
  {Albanesi}}, \bibinfo {author} {\bibfnamefont {S.}~\bibnamefont {Bernuzzi}},
  \bibinfo {author} {\bibfnamefont {T.}~\bibnamefont {Damour}}, \bibinfo
  {author} {\bibfnamefont {A.}~\bibnamefont {Nagar}}, \ and\ \bibinfo {author}
  {\bibfnamefont {A.}~\bibnamefont {Placidi}},\ }\href {\doibase
  10.1103/PhysRevD.108.084037} {\bibfield  {journal} {\bibinfo  {journal}
  {Phys. Rev. D}\ }\textbf {\bibinfo {volume} {108}},\ \bibinfo {pages}
  {084037} (\bibinfo {year} {2023})},\ \Eprint
  {http://arxiv.org/abs/2305.19336} {arXiv:2305.19336 [gr-qc]} \BibitemShut
  {NoStop}%
\bibitem [{\citenamefont {van~de Meent}\ \emph {et~al.}(2023)\citenamefont
  {van~de Meent}, \citenamefont {Buonanno}, \citenamefont {Mihaylov},
  \citenamefont {Ossokine}, \citenamefont {Pompili}, \citenamefont {Warburton},
  \citenamefont {Pound}, \citenamefont {Wardell}, \citenamefont {Durkan},\ and\
  \citenamefont {Miller}}]{vandeMeent:2023ols}%
  \BibitemOpen
  \bibfield  {author} {\bibinfo {author} {\bibfnamefont {M.}~\bibnamefont
  {van~de Meent}}, \bibinfo {author} {\bibfnamefont {A.}~\bibnamefont
  {Buonanno}}, \bibinfo {author} {\bibfnamefont {D.~P.}\ \bibnamefont
  {Mihaylov}}, \bibinfo {author} {\bibfnamefont {S.}~\bibnamefont {Ossokine}},
  \bibinfo {author} {\bibfnamefont {L.}~\bibnamefont {Pompili}}, \bibinfo
  {author} {\bibfnamefont {N.}~\bibnamefont {Warburton}}, \bibinfo {author}
  {\bibfnamefont {A.}~\bibnamefont {Pound}}, \bibinfo {author} {\bibfnamefont
  {B.}~\bibnamefont {Wardell}}, \bibinfo {author} {\bibfnamefont
  {L.}~\bibnamefont {Durkan}}, \ and\ \bibinfo {author} {\bibfnamefont
  {J.}~\bibnamefont {Miller}},\ }\href {\doibase 10.1103/PhysRevD.108.124038}
  {\bibfield  {journal} {\bibinfo  {journal} {Phys. Rev. D}\ }\textbf {\bibinfo
  {volume} {108}},\ \bibinfo {pages} {124038} (\bibinfo {year} {2023})},\
  \Eprint {http://arxiv.org/abs/2303.18026} {arXiv:2303.18026 [gr-qc]}
  \BibitemShut {NoStop}%
\bibitem [{\citenamefont {Leather}\ \emph {et~al.}(2025)\citenamefont
  {Leather}, \citenamefont {Buonanno},\ and\ \citenamefont {van~de
  Meent}}]{Leather:2025nhu}%
  \BibitemOpen
  \bibfield  {author} {\bibinfo {author} {\bibfnamefont {B.}~\bibnamefont
  {Leather}}, \bibinfo {author} {\bibfnamefont {A.}~\bibnamefont {Buonanno}}, \
  and\ \bibinfo {author} {\bibfnamefont {M.}~\bibnamefont {van~de Meent}},\
  }\href {\doibase 10.1103/6qc3-xn17} {\bibfield  {journal} {\bibinfo
  {journal} {Phys. Rev. D}\ }\textbf {\bibinfo {volume} {112}},\ \bibinfo
  {pages} {044012} (\bibinfo {year} {2025})},\ \Eprint
  {http://arxiv.org/abs/2505.11242} {arXiv:2505.11242 [gr-qc]} \BibitemShut
  {NoStop}%
\bibitem [{\citenamefont {Honet}\ \emph {et~al.}(2026)\citenamefont {Honet},
  \citenamefont {Pound},\ and\ \citenamefont {Comp{\`e}re}}]{Honet:2025gge}%
  \BibitemOpen
  \bibfield  {author} {\bibinfo {author} {\bibfnamefont {L.}~\bibnamefont
  {Honet}}, \bibinfo {author} {\bibfnamefont {A.}~\bibnamefont {Pound}}, \ and\
  \bibinfo {author} {\bibfnamefont {G.}~\bibnamefont {Comp{\`e}re}},\ }\href
  {\doibase 10.1103/rhwy-59y2} {\bibfield  {journal} {\bibinfo  {journal}
  {Phys. Rev. D}\ }\textbf {\bibinfo {volume} {113}},\ \bibinfo {pages}
  {064035} (\bibinfo {year} {2026})},\ \Eprint
  {http://arxiv.org/abs/2510.16114} {arXiv:2510.16114 [gr-qc]} \BibitemShut
  {NoStop}%
\bibitem [{\citenamefont {Laxman}\ \emph {et~al.}(2026)\citenamefont {Laxman},
  \citenamefont {Fujita},\ and\ \citenamefont {Mishra}}]{Laxman:2026xts}%
  \BibitemOpen
  \bibfield  {author} {\bibinfo {author} {\bibfnamefont {M.}~\bibnamefont
  {Laxman}}, \bibinfo {author} {\bibfnamefont {R.}~\bibnamefont {Fujita}}, \
  and\ \bibinfo {author} {\bibfnamefont {C.~K.}\ \bibnamefont {Mishra}},\
  }\href@noop {} {\  (\bibinfo {year} {2026})},\ \Eprint
  {http://arxiv.org/abs/2602.21018} {arXiv:2602.21018 [gr-qc]} \BibitemShut
  {NoStop}%
\bibitem [{\citenamefont {Huerta}\ \emph {et~al.}(2018)\citenamefont {Huerta}
  \emph {et~al.}}]{Huerta:2017kez}%
  \BibitemOpen
  \bibfield  {author} {\bibinfo {author} {\bibfnamefont {E.~A.}\ \bibnamefont
  {Huerta}} \emph {et~al.},\ }\href {\doibase 10.1103/PhysRevD.97.024031}
  {\bibfield  {journal} {\bibinfo  {journal} {Phys. Rev. D}\ }\textbf {\bibinfo
  {volume} {97}},\ \bibinfo {pages} {024031} (\bibinfo {year} {2018})},\
  \Eprint {http://arxiv.org/abs/1711.06276} {arXiv:1711.06276 [gr-qc]}
  \BibitemShut {NoStop}%
\bibitem [{\citenamefont {Paul}\ \emph {et~al.}(2025)\citenamefont {Paul},
  \citenamefont {Maurya}, \citenamefont {Henry}, \citenamefont {Sharma},
  \citenamefont {Satheesh}, \citenamefont {Divyajyoti}, \citenamefont {Kumar},\
  and\ \citenamefont {Mishra}}]{Paul:2024ujx}%
  \BibitemOpen
  \bibfield  {author} {\bibinfo {author} {\bibfnamefont {K.}~\bibnamefont
  {Paul}}, \bibinfo {author} {\bibfnamefont {A.}~\bibnamefont {Maurya}},
  \bibinfo {author} {\bibfnamefont {Q.}~\bibnamefont {Henry}}, \bibinfo
  {author} {\bibfnamefont {K.}~\bibnamefont {Sharma}}, \bibinfo {author}
  {\bibfnamefont {P.}~\bibnamefont {Satheesh}}, \bibinfo {author} {\bibnamefont
  {Divyajyoti}}, \bibinfo {author} {\bibfnamefont {P.}~\bibnamefont {Kumar}}, \
  and\ \bibinfo {author} {\bibfnamefont {C.~K.}\ \bibnamefont {Mishra}},\
  }\href {\doibase 10.1103/PhysRevD.111.084074} {\bibfield  {journal} {\bibinfo
   {journal} {Phys. Rev. D}\ }\textbf {\bibinfo {volume} {111}},\ \bibinfo
  {pages} {084074} (\bibinfo {year} {2025})},\ \Eprint
  {http://arxiv.org/abs/2409.13866} {arXiv:2409.13866 [gr-qc]} \BibitemShut
  {NoStop}%
\bibitem [{\citenamefont {Manna}\ \emph {et~al.}(2026)\citenamefont {Manna},
  \citenamefont {RoyChowdhury},\ and\ \citenamefont {Mishra}}]{Manna:2026hzd}%
  \BibitemOpen
  \bibfield  {author} {\bibinfo {author} {\bibfnamefont {P.}~\bibnamefont
  {Manna}}, \bibinfo {author} {\bibfnamefont {T.}~\bibnamefont {RoyChowdhury}},
  \ and\ \bibinfo {author} {\bibfnamefont {C.~K.}\ \bibnamefont {Mishra}},\
  }\href@noop {} {\  (\bibinfo {year} {2026})},\ \Eprint
  {http://arxiv.org/abs/2610.16958} {arXiv:2610.16958 [gr-qc]} \BibitemShut
  {NoStop}%
\bibitem [{\citenamefont {Blanchet}\ \emph {et~al.}(2023)\citenamefont
  {Blanchet}, \citenamefont {Faye}, \citenamefont {Henry}, \citenamefont
  {Larrouturou},\ and\ \citenamefont {Trestini}}]{Blanchet:2023sbv}%
  \BibitemOpen
  \bibfield  {author} {\bibinfo {author} {\bibfnamefont {L.}~\bibnamefont
  {Blanchet}}, \bibinfo {author} {\bibfnamefont {G.}~\bibnamefont {Faye}},
  \bibinfo {author} {\bibfnamefont {Q.}~\bibnamefont {Henry}}, \bibinfo
  {author} {\bibfnamefont {F.}~\bibnamefont {Larrouturou}}, \ and\ \bibinfo
  {author} {\bibfnamefont {D.}~\bibnamefont {Trestini}},\ }\href {\doibase
  10.1103/PhysRevD.108.064041} {\bibfield  {journal} {\bibinfo  {journal}
  {Phys. Rev. D}\ }\textbf {\bibinfo {volume} {108}},\ \bibinfo {pages}
  {064041} (\bibinfo {year} {2023})},\ \Eprint
  {http://arxiv.org/abs/2304.11186} {arXiv:2304.11186 [gr-qc]} \BibitemShut
  {NoStop}%
\bibitem [{\citenamefont {Fujita}(2012)}]{Fujita:2012cm}%
  \BibitemOpen
  \bibfield  {author} {\bibinfo {author} {\bibfnamefont {R.}~\bibnamefont
  {Fujita}},\ }\href {\doibase 10.1143/PTP.128.971} {\bibfield  {journal}
  {\bibinfo  {journal} {Prog. Theor. Phys.}\ }\textbf {\bibinfo {volume}
  {128}},\ \bibinfo {pages} {971} (\bibinfo {year} {2012})},\ \Eprint
  {http://arxiv.org/abs/1211.5535} {arXiv:1211.5535 [gr-qc]} \BibitemShut
  {NoStop}%
\bibitem [{\citenamefont {Sasaki}\ and\ \citenamefont
  {Tagoshi}(2003)}]{Sasaki:2003xr}%
  \BibitemOpen
  \bibfield  {author} {\bibinfo {author} {\bibfnamefont {M.}~\bibnamefont
  {Sasaki}}\ and\ \bibinfo {author} {\bibfnamefont {H.}~\bibnamefont
  {Tagoshi}},\ }\href {\doibase 10.12942/lrr-2003-6} {\bibfield  {journal}
  {\bibinfo  {journal} {Living Rev. Rel.}\ }\textbf {\bibinfo {volume} {6}},\
  \bibinfo {pages} {6} (\bibinfo {year} {2003})},\ \Eprint
  {http://arxiv.org/abs/gr-qc/0306120} {arXiv:gr-qc/0306120} \BibitemShut
  {NoStop}%
\bibitem [{\citenamefont {Pound}\ and\ \citenamefont
  {Wardell}(2021)}]{Pound:2021qin}%
  \BibitemOpen
  \bibfield  {author} {\bibinfo {author} {\bibfnamefont {A.}~\bibnamefont
  {Pound}}\ and\ \bibinfo {author} {\bibfnamefont {B.}~\bibnamefont
  {Wardell}},\ }\href@noop {} {\bibfield  {journal} {\bibinfo  {journal}
  {Handbook of Gravitational Wave Astronomy}\ } (\bibinfo {year} {2021})},\
  \Eprint {http://arxiv.org/abs/2101.04592} {arXiv:2101.04592 [gr-qc]}
  \BibitemShut {NoStop}%
\bibitem [{\citenamefont {Arun}\ \emph {et~al.}(2008)\citenamefont {Arun},
  \citenamefont {Blanchet}, \citenamefont {Iyer},\ and\ \citenamefont
  {Qusailah}}]{Arun:2007sg}%
  \BibitemOpen
  \bibfield  {author} {\bibinfo {author} {\bibfnamefont {K.~G.}\ \bibnamefont
  {Arun}}, \bibinfo {author} {\bibfnamefont {L.}~\bibnamefont {Blanchet}},
  \bibinfo {author} {\bibfnamefont {B.~R.}\ \bibnamefont {Iyer}}, \ and\
  \bibinfo {author} {\bibfnamefont {M.~S.~S.}\ \bibnamefont {Qusailah}},\
  }\href {\doibase 10.1103/PhysRevD.77.064035} {\bibfield  {journal} {\bibinfo
  {journal} {Phys. Rev. D}\ }\textbf {\bibinfo {volume} {77}},\ \bibinfo
  {pages} {064035} (\bibinfo {year} {2008})},\ \Eprint
  {http://arxiv.org/abs/0711.0302} {arXiv:0711.0302 [gr-qc]} \BibitemShut
  {NoStop}%
\bibitem [{\citenamefont {Arun}\ \emph {et~al.}(2009)\citenamefont {Arun},
  \citenamefont {Blanchet}, \citenamefont {Iyer},\ and\ \citenamefont
  {Sinha}}]{Arun:2009mc}%
  \BibitemOpen
  \bibfield  {author} {\bibinfo {author} {\bibfnamefont {K.~G.}\ \bibnamefont
  {Arun}}, \bibinfo {author} {\bibfnamefont {L.}~\bibnamefont {Blanchet}},
  \bibinfo {author} {\bibfnamefont {B.~R.}\ \bibnamefont {Iyer}}, \ and\
  \bibinfo {author} {\bibfnamefont {S.}~\bibnamefont {Sinha}},\ }\href
  {\doibase 10.1103/PhysRevD.80.124018} {\bibfield  {journal} {\bibinfo
  {journal} {Phys. Rev. D}\ }\textbf {\bibinfo {volume} {80}},\ \bibinfo
  {pages} {124018} (\bibinfo {year} {2009})},\ \Eprint
  {http://arxiv.org/abs/0908.3854} {arXiv:0908.3854 [gr-qc]} \BibitemShut
  {NoStop}%
\bibitem [{\citenamefont {Munna}(2020)}]{Munna:2020iju}%
  \BibitemOpen
  \bibfield  {author} {\bibinfo {author} {\bibfnamefont {C.}~\bibnamefont
  {Munna}},\ }\href {\doibase 10.1103/PhysRevD.102.124001} {\bibfield
  {journal} {\bibinfo  {journal} {Phys. Rev. D}\ }\textbf {\bibinfo {volume}
  {102}},\ \bibinfo {pages} {124001} (\bibinfo {year} {2020})},\ \Eprint
  {http://arxiv.org/abs/2008.10622} {arXiv:2008.10622 [gr-qc]} \BibitemShut
  {NoStop}%
\bibitem [{\citenamefont {{Darwin}}(1961)}]{1961RSPSA.263...39D}%
  \BibitemOpen
  \bibfield  {author} {\bibinfo {author} {\bibfnamefont {C.}~\bibnamefont
  {{Darwin}}},\ }\href {\doibase 10.1098/rspa.1961.0142} {\bibfield  {journal}
  {\bibinfo  {journal} {Proceedings of the Royal Society of London Series A}\
  }\textbf {\bibinfo {volume} {263}},\ \bibinfo {pages} {39} (\bibinfo {year}
  {1961})}\BibitemShut {NoStop}%
\bibitem [{\citenamefont {Cutler}\ \emph {et~al.}(1994)\citenamefont {Cutler},
  \citenamefont {Kennefick},\ and\ \citenamefont {Poisson}}]{PhysRevD.50.3816}%
  \BibitemOpen
  \bibfield  {author} {\bibinfo {author} {\bibfnamefont {C.}~\bibnamefont
  {Cutler}}, \bibinfo {author} {\bibfnamefont {D.}~\bibnamefont {Kennefick}}, \
  and\ \bibinfo {author} {\bibfnamefont {E.}~\bibnamefont {Poisson}},\ }\href
  {\doibase 10.1103/PhysRevD.50.3816} {\bibfield  {journal} {\bibinfo
  {journal} {Phys. Rev. D}\ }\textbf {\bibinfo {volume} {50}},\ \bibinfo
  {pages} {3816} (\bibinfo {year} {1994})}\BibitemShut {NoStop}%
\bibitem [{\citenamefont {Barack}\ and\ \citenamefont
  {Sago}(2010)}]{PhysRevD.81.084021}%
  \BibitemOpen
  \bibfield  {author} {\bibinfo {author} {\bibfnamefont {L.}~\bibnamefont
  {Barack}}\ and\ \bibinfo {author} {\bibfnamefont {N.}~\bibnamefont {Sago}},\
  }\href {\doibase 10.1103/PhysRevD.81.084021} {\bibfield  {journal} {\bibinfo
  {journal} {Phys. Rev. D}\ }\textbf {\bibinfo {volume} {81}},\ \bibinfo
  {pages} {084021} (\bibinfo {year} {2010})}\BibitemShut {NoStop}%
\bibitem [{\citenamefont {Sago}\ \emph {et~al.}(2026)\citenamefont {Sago},
  \citenamefont {Fujita}, \citenamefont {Isoyama},\ and\ \citenamefont
  {Nakano}}]{Sago:2026gxb}%
  \BibitemOpen
  \bibfield  {author} {\bibinfo {author} {\bibfnamefont {N.}~\bibnamefont
  {Sago}}, \bibinfo {author} {\bibfnamefont {R.}~\bibnamefont {Fujita}},
  \bibinfo {author} {\bibfnamefont {S.}~\bibnamefont {Isoyama}}, \ and\
  \bibinfo {author} {\bibfnamefont {H.}~\bibnamefont {Nakano}},\ }\href
  {\doibase 10.1093/ptep/ptag119} {\bibfield  {journal} {\bibinfo  {journal}
  {PTEP}\ }\textbf {\bibinfo {volume} {2026}},\ \bibinfo {pages} {073E04}
  (\bibinfo {year} {2026})},\ \Eprint {http://arxiv.org/abs/2603.27941}
  {arXiv:2603.27941 [gr-qc]} \BibitemShut {NoStop}%
\bibitem [{\citenamefont {Sago}\ and\ \citenamefont
  {Fujita}(2015)}]{Sago:2015rpa}%
  \BibitemOpen
  \bibfield  {author} {\bibinfo {author} {\bibfnamefont {N.}~\bibnamefont
  {Sago}}\ and\ \bibinfo {author} {\bibfnamefont {R.}~\bibnamefont {Fujita}},\
  }\href {\doibase 10.1093/ptep/ptv092} {\bibfield  {journal} {\bibinfo
  {journal} {PTEP}\ }\textbf {\bibinfo {volume} {2015}},\ \bibinfo {pages}
  {073E03} (\bibinfo {year} {2015})},\ \Eprint
  {http://arxiv.org/abs/1505.01600} {arXiv:1505.01600 [gr-qc]} \BibitemShut
  {NoStop}%
\bibitem [{\citenamefont {Castillo}\ \emph {et~al.}(2026)\citenamefont
  {Castillo}, \citenamefont {Munna}, \citenamefont {Nasipak}, \citenamefont
  {Brown},\ and\ \citenamefont
  {Evans}}]{castillo2026postnewtonianexpansionenergyangular}%
  \BibitemOpen
  \bibfield  {author} {\bibinfo {author} {\bibfnamefont {J.~C.}\ \bibnamefont
  {Castillo}}, \bibinfo {author} {\bibfnamefont {C.}~\bibnamefont {Munna}},
  \bibinfo {author} {\bibfnamefont {Z.}~\bibnamefont {Nasipak}}, \bibinfo
  {author} {\bibfnamefont {J.~D.}\ \bibnamefont {Brown}}, \ and\ \bibinfo
  {author} {\bibfnamefont {C.~R.}\ \bibnamefont {Evans}},\ }\href
  {https://arxiv.org/abs/2611.30437} {\enquote {\bibinfo {title}
  {Post-newtonian expansion of the energy and angular momentum flux radiated to
  infinity: Eccentric-equatorial orbits about a kerr black hole},}\ } (\bibinfo
  {year} {2026}),\ \Eprint {http://arxiv.org/abs/2611.30437} {arXiv:2611.30437
  [gr-qc]} \BibitemShut {NoStop}%
\bibitem [{\citenamefont {Isoyama}\ \emph {et~al.}(2022)\citenamefont
  {Isoyama}, \citenamefont {Fujita}, \citenamefont {Chua}, \citenamefont
  {Nakano}, \citenamefont {Pound},\ and\ \citenamefont
  {Sago}}]{Isoyama:2021jjd}%
  \BibitemOpen
  \bibfield  {author} {\bibinfo {author} {\bibfnamefont {S.}~\bibnamefont
  {Isoyama}}, \bibinfo {author} {\bibfnamefont {R.}~\bibnamefont {Fujita}},
  \bibinfo {author} {\bibfnamefont {A.~J.~K.}\ \bibnamefont {Chua}}, \bibinfo
  {author} {\bibfnamefont {H.}~\bibnamefont {Nakano}}, \bibinfo {author}
  {\bibfnamefont {A.}~\bibnamefont {Pound}}, \ and\ \bibinfo {author}
  {\bibfnamefont {N.}~\bibnamefont {Sago}},\ }\href {\doibase
  10.1103/PhysRevLett.128.231101} {\bibfield  {journal} {\bibinfo  {journal}
  {Phys. Rev. Lett.}\ }\textbf {\bibinfo {volume} {128}},\ \bibinfo {pages}
  {231101} (\bibinfo {year} {2022})},\ \Eprint
  {http://arxiv.org/abs/2111.05288} {arXiv:2111.05288 [gr-qc]} \BibitemShut
  {NoStop}%
\bibitem [{\citenamefont {Blanchet}(2014)}]{Blanchet:2013haa}%
  \BibitemOpen
  \bibfield  {author} {\bibinfo {author} {\bibfnamefont {L.}~\bibnamefont
  {Blanchet}},\ }\href {\doibase 10.12942/lrr-2014-2} {\bibfield  {journal}
  {\bibinfo  {journal} {Living Rev. Rel.}\ }\textbf {\bibinfo {volume} {17}},\
  \bibinfo {pages} {2} (\bibinfo {year} {2014})},\ \Eprint
  {http://arxiv.org/abs/1310.1528} {arXiv:1310.1528 [gr-qc]} \BibitemShut
  {NoStop}%
\bibitem [{\citenamefont {Damour}\ and\ \citenamefont
  {Deruelle}(1985)}]{damour-1985}%
  \BibitemOpen
  \bibfield  {author} {\bibinfo {author} {\bibfnamefont {T.}~\bibnamefont
  {Damour}}\ and\ \bibinfo {author} {\bibfnamefont {N.}~\bibnamefont
  {Deruelle}},\ }\href {http://www.numdam.org/item/AIHPA_1985__43_1_107_0/}
  {\bibfield  {journal} {\bibinfo  {journal} {Annales de l'I.H.P. Physique
  th\'eorique}\ }\textbf {\bibinfo {volume} {43}},\ \bibinfo {pages} {107}
  (\bibinfo {year} {1985})}\BibitemShut {NoStop}%
\bibitem [{\citenamefont {Damour}\ and\ \citenamefont
  {Schaefer}(1988)}]{Damour:1988mr}%
  \BibitemOpen
  \bibfield  {author} {\bibinfo {author} {\bibfnamefont {T.}~\bibnamefont
  {Damour}}\ and\ \bibinfo {author} {\bibfnamefont {G.}~\bibnamefont
  {Schaefer}},\ }\href {\doibase 10.1007/BF02828697} {\bibfield  {journal}
  {\bibinfo  {journal} {Nuovo Cim. B}\ }\textbf {\bibinfo {volume} {101}},\
  \bibinfo {pages} {127} (\bibinfo {year} {1988})}\BibitemShut {NoStop}%
\bibitem [{\citenamefont {{Sch{\"a}fer}}\ and\ \citenamefont
  {{Wex}}(1993)}]{1993PhLA..174..196S}%
  \BibitemOpen
  \bibfield  {author} {\bibinfo {author} {\bibfnamefont {G.}~\bibnamefont
  {{Sch{\"a}fer}}}\ and\ \bibinfo {author} {\bibfnamefont {N.}~\bibnamefont
  {{Wex}}},\ }\href {\doibase 10.1016/0375-9601(93)90758-R} {\bibfield
  {journal} {\bibinfo  {journal} {Physics Letters A}\ }\textbf {\bibinfo
  {volume} {174}},\ \bibinfo {pages} {196} (\bibinfo {year}
  {1993})}\BibitemShut {NoStop}%
\bibitem [{\citenamefont {{Wex}}(1995)}]{1995CQGra..12..983W}%
  \BibitemOpen
  \bibfield  {author} {\bibinfo {author} {\bibfnamefont {N.}~\bibnamefont
  {{Wex}}},\ }\href {\doibase 10.1088/0264-9381/12/4/009} {\bibfield  {journal}
  {\bibinfo  {journal} {Classical and Quantum Gravity}\ }\textbf {\bibinfo
  {volume} {12}},\ \bibinfo {pages} {983} (\bibinfo {year} {1995})}\BibitemShut
  {NoStop}%
\bibitem [{\citenamefont {Memmesheimer}\ \emph {et~al.}(2004)\citenamefont
  {Memmesheimer}, \citenamefont {Gopakumar},\ and\ \citenamefont
  {Schaefer}}]{Memmesheimer:2004cv}%
  \BibitemOpen
  \bibfield  {author} {\bibinfo {author} {\bibfnamefont {R.-M.}\ \bibnamefont
  {Memmesheimer}}, \bibinfo {author} {\bibfnamefont {A.}~\bibnamefont
  {Gopakumar}}, \ and\ \bibinfo {author} {\bibfnamefont {G.}~\bibnamefont
  {Schaefer}},\ }\href {\doibase 10.1103/PhysRevD.70.104011} {\bibfield
  {journal} {\bibinfo  {journal} {Phys. Rev. D}\ }\textbf {\bibinfo {volume}
  {70}},\ \bibinfo {eid} {104011} (\bibinfo {year} {2004})},\ \Eprint
  {http://arxiv.org/abs/gr-qc/0407049} {arXiv:gr-qc/0407049 [gr-qc]}
  \BibitemShut {NoStop}%
\bibitem [{\citenamefont {Moore}\ \emph {et~al.}(2016)\citenamefont {Moore},
  \citenamefont {Favata}, \citenamefont {Arun},\ and\ \citenamefont
  {Mishra}}]{Moore:2016qxz}%
  \BibitemOpen
  \bibfield  {author} {\bibinfo {author} {\bibfnamefont {B.}~\bibnamefont
  {Moore}}, \bibinfo {author} {\bibfnamefont {M.}~\bibnamefont {Favata}},
  \bibinfo {author} {\bibfnamefont {K.~G.}\ \bibnamefont {Arun}}, \ and\
  \bibinfo {author} {\bibfnamefont {C.~K.}\ \bibnamefont {Mishra}},\ }\href
  {\doibase 10.1103/PhysRevD.93.124061} {\bibfield  {journal} {\bibinfo
  {journal} {Phys. Rev. D}\ }\textbf {\bibinfo {volume} {93}},\ \bibinfo
  {pages} {124061} (\bibinfo {year} {2016})},\ \Eprint
  {http://arxiv.org/abs/1605.00304} {arXiv:1605.00304 [gr-qc]} \BibitemShut
  {NoStop}%
\bibitem [{\citenamefont {Konigsdorffer}\ and\ \citenamefont
  {Gopakumar}(2005)}]{Konigsdorffer:2005sc}%
  \BibitemOpen
  \bibfield  {author} {\bibinfo {author} {\bibfnamefont {C.}~\bibnamefont
  {Konigsdorffer}}\ and\ \bibinfo {author} {\bibfnamefont {A.}~\bibnamefont
  {Gopakumar}},\ }\href {\doibase 10.1103/PhysRevD.71.024039} {\bibfield
  {journal} {\bibinfo  {journal} {Phys. Rev. D}\ }\textbf {\bibinfo {volume}
  {71}},\ \bibinfo {pages} {024039} (\bibinfo {year} {2005})},\ \Eprint
  {http://arxiv.org/abs/gr-qc/0501011} {arXiv:gr-qc/0501011} \BibitemShut
  {NoStop}%
\bibitem [{\citenamefont {Klein}\ and\ \citenamefont
  {Jetzer}(2010)}]{Klein:2010ti}%
  \BibitemOpen
  \bibfield  {author} {\bibinfo {author} {\bibfnamefont {A.}~\bibnamefont
  {Klein}}\ and\ \bibinfo {author} {\bibfnamefont {P.}~\bibnamefont {Jetzer}},\
  }\href {\doibase 10.1103/PhysRevD.81.124001} {\bibfield  {journal} {\bibinfo
  {journal} {Phys. Rev. D}\ }\textbf {\bibinfo {volume} {81}},\ \bibinfo
  {pages} {124001} (\bibinfo {year} {2010})},\ \Eprint
  {http://arxiv.org/abs/1005.2046} {arXiv:1005.2046 [gr-qc]} \BibitemShut
  {NoStop}%
\bibitem [{\citenamefont {Tessmer}\ \emph {et~al.}(2010)\citenamefont
  {Tessmer}, \citenamefont {Hartung},\ and\ \citenamefont
  {Schafer}}]{Tessmer:2010hp}%
  \BibitemOpen
  \bibfield  {author} {\bibinfo {author} {\bibfnamefont {M.}~\bibnamefont
  {Tessmer}}, \bibinfo {author} {\bibfnamefont {J.}~\bibnamefont {Hartung}}, \
  and\ \bibinfo {author} {\bibfnamefont {G.}~\bibnamefont {Schafer}},\ }\href
  {\doibase 10.1088/0264-9381/27/16/165005} {\bibfield  {journal} {\bibinfo
  {journal} {Class. Quant. Grav.}\ }\textbf {\bibinfo {volume} {27}},\ \bibinfo
  {pages} {165005} (\bibinfo {year} {2010})},\ \Eprint
  {http://arxiv.org/abs/1003.2735} {arXiv:1003.2735 [gr-qc]} \BibitemShut
  {NoStop}%
\bibitem [{\citenamefont {Tessmer}\ \emph {et~al.}(2013)\citenamefont
  {Tessmer}, \citenamefont {Hartung},\ and\ \citenamefont
  {Schafer}}]{Tessmer:2012xr}%
  \BibitemOpen
  \bibfield  {author} {\bibinfo {author} {\bibfnamefont {M.}~\bibnamefont
  {Tessmer}}, \bibinfo {author} {\bibfnamefont {J.}~\bibnamefont {Hartung}}, \
  and\ \bibinfo {author} {\bibfnamefont {G.}~\bibnamefont {Schafer}},\ }\href
  {\doibase 10.1088/0264-9381/30/1/015007} {\bibfield  {journal} {\bibinfo
  {journal} {Class. Quant. Grav.}\ }\textbf {\bibinfo {volume} {30}},\ \bibinfo
  {pages} {015007} (\bibinfo {year} {2013})},\ \Eprint
  {http://arxiv.org/abs/1207.6961} {arXiv:1207.6961 [gr-qc]} \BibitemShut
  {NoStop}%
\bibitem [{\citenamefont {Henry}\ and\ \citenamefont
  {Khalil}(2023)}]{Henry:2023tka}%
  \BibitemOpen
  \bibfield  {author} {\bibinfo {author} {\bibfnamefont {Q.}~\bibnamefont
  {Henry}}\ and\ \bibinfo {author} {\bibfnamefont {M.}~\bibnamefont {Khalil}},\
  }\href {\doibase 10.1103/PhysRevD.108.104016} {\bibfield  {journal} {\bibinfo
   {journal} {Phys. Rev. D}\ }\textbf {\bibinfo {volume} {108}},\ \bibinfo
  {pages} {104016} (\bibinfo {year} {2023})},\ \Eprint
  {http://arxiv.org/abs/2308.13606} {arXiv:2308.13606 [gr-qc]} \BibitemShut
  {NoStop}%
\bibitem [{\citenamefont {Trestini}\ and\ \citenamefont
  {Steinhoff}(2026)}]{Trestini:2026fvg}%
  \BibitemOpen
  \bibfield  {author} {\bibinfo {author} {\bibfnamefont {D.}~\bibnamefont
  {Trestini}}\ and\ \bibinfo {author} {\bibfnamefont {J.}~\bibnamefont
  {Steinhoff}},\ }\href@noop {} {\  (\bibinfo {year} {2026})},\ \Eprint
  {http://arxiv.org/abs/2608.31072} {arXiv:2608.31072 [gr-qc]} \BibitemShut
  {NoStop}%
\bibitem [{\citenamefont {Ruiz}(1986)}]{Ruiz:1986}%
  \BibitemOpen
  \bibfield  {author} {\bibinfo {author} {\bibfnamefont {E.}~\bibnamefont
  {Ruiz}},\ }\href {\doibase 10.1007/BF00770202} {\bibfield  {journal}
  {\bibinfo  {journal} {Gen. Rel. Grav.}\ }\textbf {\bibinfo {volume} {18}},\
  \bibinfo {pages} {805} (\bibinfo {year} {1986})}\BibitemShut {NoStop}%
\bibitem [{\citenamefont {Sadu}\ and\ \citenamefont
  {Vanhove}(2026)}]{Sadu:2026wnn}%
  \BibitemOpen
  \bibfield  {author} {\bibinfo {author} {\bibfnamefont {A.}~\bibnamefont
  {Sadu}}\ and\ \bibinfo {author} {\bibfnamefont {P.}~\bibnamefont {Vanhove}},\
  }\href@noop {} {\  (\bibinfo {year} {2026})},\ \Eprint
  {http://arxiv.org/abs/2611.27573} {arXiv:2611.27573 [hep-th]} \BibitemShut
  {NoStop}%
\bibitem [{\citenamefont {Xing}\ \emph {et~al.}(2026)\citenamefont {Xing},
  \citenamefont {He},\ and\ \citenamefont {Cao}}]{Xing:2026rad}%
  \BibitemOpen
  \bibfield  {author} {\bibinfo {author} {\bibfnamefont {Z.}~\bibnamefont
  {Xing}}, \bibinfo {author} {\bibfnamefont {X.}~\bibnamefont {He}}, \ and\
  \bibinfo {author} {\bibfnamefont {Z.}~\bibnamefont {Cao}},\ }\href@noop {} {\
   (\bibinfo {year} {2026})},\ \Eprint {http://arxiv.org/abs/2611.31994}
  {arXiv:2611.31994 [gr-qc]} \BibitemShut {NoStop}%
\bibitem [{\citenamefont {Laxman}(2026)}]{Laxman:2026QKsuppl}%
  \BibitemOpen
  \bibfield  {author} {\bibinfo {author} {\bibfnamefont {M.}~\bibnamefont
  {Laxman}},\ }\href@noop {} {\enquote {\bibinfo {title} {{QK parametrization
  of eccentric equatorial Kerr geodesics in harmonic coordinates through 5PN
  order}},}\ }\bibinfo {howpublished}
  {\url{https://github.com/mlaxmanvmani/QK-parametrization-of-eccentric-equatorial-Kerr-geodesics-in-harmonic-coordinates-through-5PN-order}}
  (\bibinfo {year} {2026}),\ \bibinfo {note} {gitHub repository}\BibitemShut
  {NoStop}%
\bibitem [{\citenamefont {Carter}(1968)}]{Carter:1968rr}%
  \BibitemOpen
  \bibfield  {author} {\bibinfo {author} {\bibfnamefont {B.}~\bibnamefont
  {Carter}},\ }\href {\doibase 10.1103/PhysRev.174.1559} {\bibfield  {journal}
  {\bibinfo  {journal} {Phys. Rev.}\ }\textbf {\bibinfo {volume} {174}},\
  \bibinfo {pages} {1559} (\bibinfo {year} {1968})}\BibitemShut {NoStop}%
\bibitem [{\citenamefont {Bardeen}\ \emph {et~al.}(1972)\citenamefont
  {Bardeen}, \citenamefont {Press},\ and\ \citenamefont
  {Teukolsky}}]{Bardeen:1972fi}%
  \BibitemOpen
  \bibfield  {author} {\bibinfo {author} {\bibfnamefont {J.~M.}\ \bibnamefont
  {Bardeen}}, \bibinfo {author} {\bibfnamefont {W.~H.}\ \bibnamefont {Press}},
  \ and\ \bibinfo {author} {\bibfnamefont {S.~A.}\ \bibnamefont {Teukolsky}},\
  }\href {\doibase 10.1086/151796} {\bibfield  {journal} {\bibinfo  {journal}
  {Astrophys. J.}\ }\textbf {\bibinfo {volume} {178}},\ \bibinfo {pages} {347}
  (\bibinfo {year} {1972})}\BibitemShut {NoStop}%
\bibitem [{\citenamefont {Chandrasekhar}(1983)}]{Chandrasekhar1983}%
  \BibitemOpen
  \bibfield  {author} {\bibinfo {author} {\bibfnamefont {S.}~\bibnamefont
  {Chandrasekhar}},\ }\href@noop {} {\emph {\bibinfo {title} {The Mathematical
  Theory of Black Holes}}},\ \bibinfo {series} {International Series of
  Monographs on Physics}, Vol.~\bibinfo {volume} {69}\ (\bibinfo  {publisher}
  {Oxford University Press},\ \bibinfo {address} {Oxford},\ \bibinfo {year}
  {1983})\BibitemShut {NoStop}%
\bibitem [{\citenamefont {Glampedakis}\ and\ \citenamefont
  {Kennefick}(2002)}]{Glampedakis:2002ya}%
  \BibitemOpen
  \bibfield  {author} {\bibinfo {author} {\bibfnamefont {K.}~\bibnamefont
  {Glampedakis}}\ and\ \bibinfo {author} {\bibfnamefont {D.}~\bibnamefont
  {Kennefick}},\ }\href {\doibase 10.1103/PhysRevD.66.044002} {\bibfield
  {journal} {\bibinfo  {journal} {Phys. Rev. D}\ }\textbf {\bibinfo {volume}
  {66}},\ \bibinfo {pages} {044002} (\bibinfo {year} {2002})},\ \Eprint
  {http://arxiv.org/abs/gr-qc/0203086} {arXiv:gr-qc/0203086} \BibitemShut
  {NoStop}%
\bibitem [{\citenamefont {Schmidt}(2002)}]{Schmidt:2002qk}%
  \BibitemOpen
  \bibfield  {author} {\bibinfo {author} {\bibfnamefont {W.}~\bibnamefont
  {Schmidt}},\ }\href {\doibase 10.1088/0264-9381/19/10/314} {\bibfield
  {journal} {\bibinfo  {journal} {Class. Quant. Grav.}\ }\textbf {\bibinfo
  {volume} {19}},\ \bibinfo {pages} {2743} (\bibinfo {year} {2002})},\ \Eprint
  {http://arxiv.org/abs/gr-qc/0202090} {arXiv:gr-qc/0202090} \BibitemShut
  {NoStop}%
\bibitem [{\citenamefont {Drasco}\ and\ \citenamefont
  {Hughes}(2004)}]{Drasco:2003ky}%
  \BibitemOpen
  \bibfield  {author} {\bibinfo {author} {\bibfnamefont {S.}~\bibnamefont
  {Drasco}}\ and\ \bibinfo {author} {\bibfnamefont {S.~A.}\ \bibnamefont
  {Hughes}},\ }\href {\doibase 10.1103/PhysRevD.69.044015} {\bibfield
  {journal} {\bibinfo  {journal} {Phys. Rev. D}\ }\textbf {\bibinfo {volume}
  {69}},\ \bibinfo {pages} {044015} (\bibinfo {year} {2004})},\ \Eprint
  {http://arxiv.org/abs/astro-ph/0308479} {arXiv:astro-ph/0308479} \BibitemShut
  {NoStop}%
\bibitem [{\citenamefont {Fujita}\ and\ \citenamefont
  {Hikida}(2009)}]{Fujita:2009bp}%
  \BibitemOpen
  \bibfield  {author} {\bibinfo {author} {\bibfnamefont {R.}~\bibnamefont
  {Fujita}}\ and\ \bibinfo {author} {\bibfnamefont {W.}~\bibnamefont
  {Hikida}},\ }\href {\doibase 10.1088/0264-9381/26/13/135002} {\bibfield
  {journal} {\bibinfo  {journal} {Class. Quant. Grav.}\ }\textbf {\bibinfo
  {volume} {26}},\ \bibinfo {pages} {135002} (\bibinfo {year} {2009})},\
  \Eprint {http://arxiv.org/abs/0906.1420} {arXiv:0906.1420 [gr-qc]}
  \BibitemShut {NoStop}%
\bibitem [{\citenamefont {Bini}\ \emph {et~al.}(2016)\citenamefont {Bini},
  \citenamefont {Geralico},\ and\ \citenamefont {Jantzen}}]{Bini:2016qtx}%
  \BibitemOpen
  \bibfield  {author} {\bibinfo {author} {\bibfnamefont {D.}~\bibnamefont
  {Bini}}, \bibinfo {author} {\bibfnamefont {A.}~\bibnamefont {Geralico}}, \
  and\ \bibinfo {author} {\bibfnamefont {R.~T.}\ \bibnamefont {Jantzen}},\
  }\href {\doibase 10.1103/PhysRevD.94.064066} {\bibfield  {journal} {\bibinfo
  {journal} {Phys. Rev. D}\ }\textbf {\bibinfo {volume} {94}},\ \bibinfo
  {pages} {064066} (\bibinfo {year} {2016})},\ \Eprint
  {http://arxiv.org/abs/1607.08427} {arXiv:1607.08427 [gr-qc]} \BibitemShut
  {NoStop}%
\bibitem [{\citenamefont {van~de Meent}(2020)}]{vandeMeent:2019cam}%
  \BibitemOpen
  \bibfield  {author} {\bibinfo {author} {\bibfnamefont {M.}~\bibnamefont
  {van~de Meent}},\ }\href {\doibase 10.1088/1361-6382/ab79d5} {\bibfield
  {journal} {\bibinfo  {journal} {Class. Quant. Grav.}\ }\textbf {\bibinfo
  {volume} {37}},\ \bibinfo {pages} {145007} (\bibinfo {year} {2020})},\
  \Eprint {http://arxiv.org/abs/1906.05090} {arXiv:1906.05090 [gr-qc]}
  \BibitemShut {NoStop}%
\bibitem [{\citenamefont {Barausse}\ \emph {et~al.}(2009)\citenamefont
  {Barausse}, \citenamefont {Racine},\ and\ \citenamefont
  {Buonanno}}]{Barausse:2009aa}%
  \BibitemOpen
  \bibfield  {author} {\bibinfo {author} {\bibfnamefont {E.}~\bibnamefont
  {Barausse}}, \bibinfo {author} {\bibfnamefont {E.}~\bibnamefont {Racine}}, \
  and\ \bibinfo {author} {\bibfnamefont {A.}~\bibnamefont {Buonanno}},\ }\href
  {\doibase 10.1103/PhysRevD.85.069904} {\bibfield  {journal} {\bibinfo
  {journal} {Phys. Rev. D}\ }\textbf {\bibinfo {volume} {80}},\ \bibinfo
  {pages} {104025} (\bibinfo {year} {2009})},\ \bibinfo {note} {[Erratum:
  Phys.Rev.D 85, 069904 (2012)]},\ \Eprint {http://arxiv.org/abs/0907.4745}
  {arXiv:0907.4745 [gr-qc]} \BibitemShut {NoStop}%
\bibitem [{\citenamefont {Favata}(2011)}]{Favata:2010ic}%
  \BibitemOpen
  \bibfield  {author} {\bibinfo {author} {\bibfnamefont {M.}~\bibnamefont
  {Favata}},\ }\href {\doibase 10.1103/PhysRevD.83.024028} {\bibfield
  {journal} {\bibinfo  {journal} {Phys. Rev. D}\ }\textbf {\bibinfo {volume}
  {83}},\ \bibinfo {pages} {024028} (\bibinfo {year} {2011})},\ \Eprint
  {http://arxiv.org/abs/1010.2553} {arXiv:1010.2553 [gr-qc]} \BibitemShut
  {NoStop}%
\bibitem [{\citenamefont {Munna}(2023)}]{Munna:2023wce}%
  \BibitemOpen
  \bibfield  {author} {\bibinfo {author} {\bibfnamefont {C.}~\bibnamefont
  {Munna}},\ }\href {\doibase 10.1103/PhysRevD.108.084012} {\bibfield
  {journal} {\bibinfo  {journal} {Phys. Rev. D}\ }\textbf {\bibinfo {volume}
  {108}},\ \bibinfo {pages} {084012} (\bibinfo {year} {2023})},\ \Eprint
  {http://arxiv.org/abs/2307.11158} {arXiv:2307.11158 [gr-qc]} \BibitemShut
  {NoStop}%
\bibitem [{\citenamefont {Munna}\ \emph {et~al.}(2023)\citenamefont {Munna},
  \citenamefont {Evans},\ and\ \citenamefont {Forseth}}]{Munna:2023vds}%
  \BibitemOpen
  \bibfield  {author} {\bibinfo {author} {\bibfnamefont {C.}~\bibnamefont
  {Munna}}, \bibinfo {author} {\bibfnamefont {C.~R.}\ \bibnamefont {Evans}}, \
  and\ \bibinfo {author} {\bibfnamefont {E.}~\bibnamefont {Forseth}},\ }\href
  {\doibase 10.1103/PhysRevD.108.044039} {\bibfield  {journal} {\bibinfo
  {journal} {Phys. Rev. D}\ }\textbf {\bibinfo {volume} {108}},\ \bibinfo
  {pages} {044039} (\bibinfo {year} {2023})},\ \Eprint
  {http://arxiv.org/abs/2306.12481} {arXiv:2306.12481 [gr-qc]} \BibitemShut
  {NoStop}%
\bibitem [{\citenamefont {Bini}\ and\ \citenamefont
  {Geralico}(2019)}]{Bini:2019lcd}%
  \BibitemOpen
  \bibfield  {author} {\bibinfo {author} {\bibfnamefont {D.}~\bibnamefont
  {Bini}}\ and\ \bibinfo {author} {\bibfnamefont {A.}~\bibnamefont
  {Geralico}},\ }\href {\doibase 10.1103/PhysRevD.100.104002} {\bibfield
  {journal} {\bibinfo  {journal} {Phys. Rev. D}\ }\textbf {\bibinfo {volume}
  {100}},\ \bibinfo {pages} {104002} (\bibinfo {year} {2019})},\ \Eprint
  {http://arxiv.org/abs/1907.11080} {arXiv:1907.11080 [gr-qc]} \BibitemShut
  {NoStop}%
\bibitem [{\citenamefont {Boetzel}\ \emph {et~al.}(2017)\citenamefont
  {Boetzel}, \citenamefont {Susobhanan}, \citenamefont {Gopakumar},
  \citenamefont {Klein},\ and\ \citenamefont {Jetzer}}]{Boetzel:2017zza}%
  \BibitemOpen
  \bibfield  {author} {\bibinfo {author} {\bibfnamefont {Y.}~\bibnamefont
  {Boetzel}}, \bibinfo {author} {\bibfnamefont {A.}~\bibnamefont {Susobhanan}},
  \bibinfo {author} {\bibfnamefont {A.}~\bibnamefont {Gopakumar}}, \bibinfo
  {author} {\bibfnamefont {A.}~\bibnamefont {Klein}}, \ and\ \bibinfo {author}
  {\bibfnamefont {P.}~\bibnamefont {Jetzer}},\ }\href {\doibase
  10.1103/PhysRevD.96.044011} {\bibfield  {journal} {\bibinfo  {journal} {Phys.
  Rev. D}\ }\textbf {\bibinfo {volume} {96}},\ \bibinfo {eid} {044011}
  (\bibinfo {year} {2017})},\ \Eprint {http://arxiv.org/abs/1707.02088}
  {arXiv:1707.02088 [gr-qc]} \BibitemShut {NoStop}%
\bibitem [{\citenamefont {Sridhar}\ \emph {et~al.}(2025)\citenamefont
  {Sridhar}, \citenamefont {Bhattacharyya}, \citenamefont {Paul},\ and\
  \citenamefont {Mishra}}]{Sridhar:2024zms}%
  \BibitemOpen
  \bibfield  {author} {\bibinfo {author} {\bibfnamefont {O.}~\bibnamefont
  {Sridhar}}, \bibinfo {author} {\bibfnamefont {S.}~\bibnamefont
  {Bhattacharyya}}, \bibinfo {author} {\bibfnamefont {K.}~\bibnamefont {Paul}},
  \ and\ \bibinfo {author} {\bibfnamefont {C.~K.}\ \bibnamefont {Mishra}},\
  }\href {\doibase 10.1103/7xw4-flsn} {\bibfield  {journal} {\bibinfo
  {journal} {Phys. Rev. D}\ }\textbf {\bibinfo {volume} {112}},\ \bibinfo
  {pages} {024026} (\bibinfo {year} {2025})},\ \Eprint
  {http://arxiv.org/abs/2412.10909} {arXiv:2412.10909 [gr-qc]} \BibitemShut
  {NoStop}%
\bibitem [{\citenamefont {Weinberg}(1972)}]{Weinberg:1972kfs}%
  \BibitemOpen
  \bibfield  {author} {\bibinfo {author} {\bibfnamefont {S.}~\bibnamefont
  {Weinberg}},\ }\href@noop {} {\emph {\bibinfo {title} {{Gravitation and
  Cosmology: Principles and Applications of the General Theory of
  Relativity}}}}\ (\bibinfo  {publisher} {John Wiley and Sons},\ \bibinfo
  {address} {New York},\ \bibinfo {year} {1972})\BibitemShut {NoStop}%
\bibitem [{\citenamefont {Fock}(1959)}]{Fock:1959}%
  \BibitemOpen
  \bibfield  {author} {\bibinfo {author} {\bibfnamefont {V.~A.}\ \bibnamefont
  {Fock}},\ }\href@noop {} {\emph {\bibinfo {title} {{The Theory of Space, Time
  and Gravitation}}}}\ (\bibinfo  {publisher} {Pergamon Press},\ \bibinfo
  {address} {London},\ \bibinfo {year} {1959})\ \bibinfo {note} {translated
  from the Russian by N. Kemmer}\BibitemShut {NoStop}%
\bibitem [{\citenamefont {Bi{\v{c}}{\'a}k}\ and\ \citenamefont
  {Katz}(2005)}]{Bicak:2005ab}%
  \BibitemOpen
  \bibfield  {author} {\bibinfo {author} {\bibfnamefont {J.}~\bibnamefont
  {Bi{\v{c}}{\'a}k}}\ and\ \bibinfo {author} {\bibfnamefont {J.}~\bibnamefont
  {Katz}},\ }\href@noop {} {\bibfield  {journal} {\bibinfo  {journal} {Czech.
  J. Phys.}\ }\textbf {\bibinfo {volume} {55}},\ \bibinfo {pages} {105}
  (\bibinfo {year} {2005})},\ \Eprint {http://arxiv.org/abs/gr-qc/0503018}
  {arXiv:gr-qc/0503018} \BibitemShut {NoStop}%
\bibitem [{\citenamefont {Liu}(1998)}]{Liu:1998}%
  \BibitemOpen
  \bibfield  {author} {\bibinfo {author} {\bibfnamefont {Q.-h.}\ \bibnamefont
  {Liu}},\ }\href {\doibase 10.1088/0256-307X/15/5/001} {\bibfield  {journal}
  {\bibinfo  {journal} {Chin. Phys. Lett.}\ }\textbf {\bibinfo {volume} {15}},\
  \bibinfo {pages} {313} (\bibinfo {year} {1998})}\BibitemShut {NoStop}%
\bibitem [{\citenamefont {Cook}\ and\ \citenamefont
  {Scheel}(1997)}]{Cook:1997qc}%
  \BibitemOpen
  \bibfield  {author} {\bibinfo {author} {\bibfnamefont {G.~B.}\ \bibnamefont
  {Cook}}\ and\ \bibinfo {author} {\bibfnamefont {M.~A.}\ \bibnamefont
  {Scheel}},\ }\href {\doibase 10.1103/PhysRevD.56.4775} {\bibfield  {journal}
  {\bibinfo  {journal} {Phys. Rev. D}\ }\textbf {\bibinfo {volume} {56}},\
  \bibinfo {pages} {4775} (\bibinfo {year} {1997})}\BibitemShut {NoStop}%
\bibitem [{\citenamefont {{Jiang}}\ and\ \citenamefont
  {{Lin}}(2014)}]{2014GReGr..46.1671J}%
  \BibitemOpen
  \bibfield  {author} {\bibinfo {author} {\bibfnamefont {C.}~\bibnamefont
  {{Jiang}}}\ and\ \bibinfo {author} {\bibfnamefont {W.}~\bibnamefont
  {{Lin}}},\ }\href {\doibase 10.1007/s10714-014-1671-9} {\bibfield  {journal}
  {\bibinfo  {journal} {General Relativity and Gravitation}\ }\textbf {\bibinfo
  {volume} {46}},\ \bibinfo {eid} {1671} (\bibinfo {year} {2014})}\BibitemShut
  {NoStop}%
\bibitem [{\citenamefont {Hergt}\ and\ \citenamefont
  {Sch\"afer}(2008)}]{Hergt:2007ha}%
  \BibitemOpen
  \bibfield  {author} {\bibinfo {author} {\bibfnamefont {S.}~\bibnamefont
  {Hergt}}\ and\ \bibinfo {author} {\bibfnamefont {G.}~\bibnamefont
  {Sch\"afer}},\ }\href {\doibase 10.1103/PhysRevD.77.104001} {\bibfield
  {journal} {\bibinfo  {journal} {Phys. Rev. D}\ }\textbf {\bibinfo {volume}
  {77}},\ \bibinfo {pages} {104001} (\bibinfo {year} {2008})},\ \Eprint
  {http://arxiv.org/abs/0712.1515} {arXiv:0712.1515 [gr-qc]} \BibitemShut
  {NoStop}%
\bibitem [{\citenamefont {Ireland}\ \emph {et~al.}(2016)\citenamefont
  {Ireland}, \citenamefont {Mundim}, \citenamefont {Nakano},\ and\
  \citenamefont {Campanelli}}]{PhysRevD.93.104057}%
  \BibitemOpen
  \bibfield  {author} {\bibinfo {author} {\bibfnamefont {B.}~\bibnamefont
  {Ireland}}, \bibinfo {author} {\bibfnamefont {B.~C.}\ \bibnamefont {Mundim}},
  \bibinfo {author} {\bibfnamefont {H.}~\bibnamefont {Nakano}}, \ and\ \bibinfo
  {author} {\bibfnamefont {M.}~\bibnamefont {Campanelli}},\ }\href {\doibase
  10.1103/PhysRevD.93.104057} {\bibfield  {journal} {\bibinfo  {journal} {Phys.
  Rev. D}\ }\textbf {\bibinfo {volume} {93}},\ \bibinfo {pages} {104057}
  (\bibinfo {year} {2016})}\BibitemShut {NoStop}%
\end{thebibliography}%
\end{document}